\documentclass[12pt]{article}

\usepackage[margin=1in]{geometry}
\usepackage[onehalfspacing]{setspace}
\usepackage{amsmath,amssymb,amsthm}
\usepackage{graphicx}
\usepackage{booktabs}
\usepackage[round]{natbib}
\usepackage{xcolor}
\definecolor{linkblue}{RGB}{36,66,120}
\usepackage[colorlinks=true,linkcolor=linkblue,citecolor=linkblue,urlcolor=linkblue]{hyperref}
\usepackage{microtype}

\usepackage{tikz}
\usepackage{pgfplots}
\pgfplotsset{compat=1.18}
\usetikzlibrary{arrows.meta,patterns,patterns.meta,calc}
\definecolor{figblue}{HTML}{2456A4}
\definecolor{figred}{HTML}{B03A2E}
\definecolor{figgreen}{HTML}{2E7D5B}
\definecolor{figgray}{HTML}{666666}
\definecolor{figdark}{HTML}{333333}
\definecolor{figshade}{HTML}{F5DDDA}
\definecolor{figgold}{HTML}{C47F17}

\pgfplotsset{
  figstyle/.style={
    scale only axis,
    axis lines=left,
    axis line style={line width=0.4pt,figdark,-},
    tick style={line width=0.4pt,figdark},
    tick align=outside,
    tick label style={font=\scriptsize},
    label style={font=\footnotesize},
    title style={font=\footnotesize,yshift=1pt},
    legend style={draw=none,fill=none,font=\scriptsize,inner sep=1pt,
                  row sep=-1pt,/tikz/every even column/.append style={column sep=3pt}},
    legend cell align=left,
    clip mode=individual,
  },
}
\tikzset{figarrow/.style={-{Latex[length=1.5mm,width=1.1mm]},line width=0.7pt}}

\newtheorem{theorem}{Theorem}
\newtheorem{proposition}{Proposition}
\newtheorem{lemma}{Lemma}
\newtheorem{corollary}{Corollary}

\theoremstyle{definition}
\newtheorem{example}{Example}
\theoremstyle{remark}

\newcommand{\R}{\mathbb{R}}
\newcommand{\E}{\mathbb{E}}
\newcommand{\Var}{\mathrm{Var}}

\newcommand{\cN}{\mathcal{N}}
\newcommand{\cP}{\mathcal{P}}

\newcommand{\norm}[1]{\lVert #1\rVert}

\title{AI Alignment: Incomplete Communication and Guardrail Design}
\author{Tan Gan\thanks{Department of Management, London School of Economics and Political Science. Email: \texttt{t.gan2@lse.ac.uk}.}
\and Yingkai Li\thanks{Department of Economics, National University of Singapore. Email: \texttt{yk.li@nus.edu.sg}.}}
\date{}

\begin{document}
\maketitle

\begin{abstract}
We model AI as an agent whose preferences can be changed by instructions of the principal (the user), and we study AI alignment problems caused by the user's inability to communicate her preferences perfectly. The user delegates a high-dimensional decision to an AI that observes the state but whose default preferences differ from hers. She can state her preferences on a limited number of dimensions, perfectly aligning the AI with her on those dimensions, and can impose guardrails on its actions. Without guardrails, no instruction hurts, the values of instructions are additive, and she should communicate the most misaligned dimensions. With ambiguity about the state distribution beyond its known mean and covariance, (i) a single linear guardrail or no guardrail is optimal; (ii) greater uncertainty on a dimension favors communicating it, whereas larger misalignment need not; (iii) communicating some dimensions can be worse than not communicating at all, but communicating where uncertainty remains greatest never backfires; (iv) instructions that are each worth giving are weak complements.

\vspace{8pt}

\vspace{3pt}
\end{abstract}

\newpage

\section{Introduction}\label{sec:intro}

AI systems increasingly act on behalf of their users. Shopping and travel assistants place orders and book itineraries, coding agents modify software, and financial assistants rebalance portfolios. These systems are often better informed than their users about how a task should be carried out: they can compare far more products, read an entire code base, or monitor markets continuously. Yet an AI that acts on its own information may do something different from what its user wants, or even from what she imagines it would do. A travel assistant may book the cheapest itinerary when the user cares more about arrival times, and a coding agent may delete code that the user wanted left untouched. This gap between what an AI does and what its user wants is the AI alignment problem.

An AI agent differs from a human agent in an important respect. In classical principal--agent problems, the principal takes the agent's preferences as given and can only design mechanisms to provide incentives. An AI's objective, by contrast, can be adjusted by its user, as long as she can articulate the adjustment clearly: a user who tells a travel assistant that arrival times matter more than price changes what it optimizes. The difficulty is that the user's preferences span many dimensions of a task, whereas she can articulate only a few of them in her instructions. Communication is therefore incomplete, and the user can align the AI's preferences only partially. This raises two questions. Which preferences should a user communicate when she cannot communicate all of them? And how should communication be combined with other instruments that address misalignment, such as guardrails that restrict the actions an AI may take: a spending limit for a shopping assistant, permissions for a coding agent, or limits on trade sizes for a financial assistant?

To answer these questions, we adopt a delegation framework in which a user (she) delegates a decision $a$ with $n$ dimensions to an AI (it). The AI privately observes the state $\theta$, and its loss function is quadratic, with a default objective of matching the action to the state. The user also has a quadratic loss function, but she wants to match the action $a$ to $\theta+b$, where the constant vector $b$ reflects her personal preferences; we call $b$ the \emph{misalignment} between the AI's default preferences and hers. We tweak the standard delegation model by allowing the user to change the AI's preferences by stating her preferences on at most $k$ dimensions; this limit captures her limited attention or ability to articulate preferences. We call the set of dimensions she communicates her \emph{instruction set}. The AI follows her instructions literally: its objective is adjusted to equal hers on the communicated dimensions, and its default objective remains unchanged on the other dimensions. Communication thus removes the misalignment on the communicated dimensions and leaves a \emph{residual misalignment} on the others.

In addition to choosing her instruction set, the user designs a \emph{guardrail}, that is, a delegation set that restricts the actions available to the AI. Bayesian optimal delegation sets in multidimensional environments are difficult to characterize and sensitive to the distribution of the state. We therefore assume that the user only knows the mean and covariance of the state but not its distribution, and that she evaluates each combination of instruction set and guardrail by its worst-case expected loss over all distributions with these moments. We refer to this as moment ambiguity. This max--min approach suits the human--AI context, where users increasingly delegate many and varied tasks, often without being familiar enough with a task to design guardrails based on detailed distributional knowledge.\footnote{Full-stack software development is an example. With AI assistance, a single worker now proposes the requirements and completes both the main functional program and the user interface. Before AI, these tasks were completed by different groups, so no one is an expert in all of them.} We assume that the covariance matrix is a diagonal matrix shaped by the variance of the state in each dimension. We interpret the variance on a dimension as the \emph{uncertainty} on that dimension: it measures how much the user's ideal action varies with information available to the AI.

Without guardrails, the optimal communication is simple. The total loss equals the sum of the squared losses caused by the residual misalignment in each dimension that is not communicated. Consequently, an instruction is worth the squared misalignment it removes. Hence no instruction hurts, the values of communicating different dimensions are additive, and the uncertainty on a dimension plays no role in optimal communication: the user should optimally communicate the most misaligned dimensions (Proposition~\ref{prop:benchmark}). Guardrails change all three conclusions.

Our first result characterizes the optimal guardrail for any misalignment that communication leaves in place. The user optimally either grants the AI full discretion or imposes a single linear guardrail through her ex-ante ideal action, and no incentive-compatible stochastic mechanism does better (Theorem~\ref{thm:robust}). A linear guardrail works like a budget whose prices the user sets: it bounds a weighted sum of the AI's actions by the level attained by her ex-ante ideal action. It controls misalignment in one direction and discards the AI's information only along that direction: the AI can still adjust its actions along the boundary. The optimal weight on dimension~$i$ is proportional to $d_i/(v_i+\lambda)$, where $d_i$ is the residual misalignment, $v_i$ is the uncertainty, and $\lambda\ge0$, common to all dimensions, is the \emph{value of guardrail design}: the reduction in loss that the guardrail achieves relative to full discretion. The guardrail therefore restricts the AI most where it is most misaligned and where restriction discards the least information, and it places no weight on dimensions on which the AI is already aligned. The theorem gives the user's loss at every residual misalignment, and hence a simple expression for the value of communication.

We then study which dimensions the user should prioritize. With an optimally designed guardrail, the user's optimal communication starts to depend on the uncertainty on each dimension, and she need not communicate the most misaligned dimensions. Intuitively, large misalignment on a dimension with little uncertainty can be left to the guardrail: restricting the AI there discards little information, so the user can control this conflict directly and spend her instructions on dimensions where restriction would be costly. In general, the user's ``willingness'' to communicate one dimension is monotone in its uncertainty but single-peaked in its misalignment. Formally, holding everything else fixed, communicating one dimension is optimal if and only if its uncertainty is at least a threshold. In contrast, communicating one dimension is optimal if and only if the size of its misalignment is in an interval, which is bounded from both sides when the uncertainty on the dimension is relatively small (Proposition~\ref{prop:selection}).

Despite this nuance on the effect of misalignment, a dimension with both larger misalignment and more uncertainty than another misaligned dimension always receives priority (Proposition~\ref{prop:exchange}). Consequently, with equal misalignment it is optimal to communicate the most uncertain dimensions, and with equal uncertainty it is optimal to communicate the most misaligned dimensions (Corollary~\ref{cor:equal}).

The joint design of instructions and guardrails also means that communication can backfire. Under full discretion, a truthful instruction always helps, because it removes a conflict without affecting anything else. Once the user also designs a guardrail, a truthful instruction can leave her worse off than if she had not given it, even though she redesigns the guardrail around it. To see why, suppose the AI is highly misaligned on a dimension with little uncertainty, and consider a guardrail that places most of its weight on this dimension and a small weight on the others. The guardrail keeps the AI far from its ideal action on that dimension, so the AI is eager to free up room for it by giving way elsewhere, as if it were less misaligned on those dimensions. The small restriction on the other dimensions barely interferes with the AI's use of information there, and the restriction falls mainly on a dimension where the user's ideal action barely varies. Correcting the large misalignment removes this effect, so the user must either bear the remaining misalignment or restrict the AI where its information matters. Communicating a dimension therefore backfires at sufficiently large misalignment exactly when its uncertainty is below the user's loss after the correction (Proposition~\ref{prop:hurt}).

Nevertheless, backfiring only happens with badly chosen dimensions, and there are always some instruction sets that guarantee that communication never hurts. We call an instruction set \emph{uniformly safe} if communicating it truthfully is weakly beneficial at every misalignment vector. The uniformly safe instruction sets are exactly those whose dimensions are at least as uncertain as every dimension left uncommunicated (Theorem~\ref{thm:safe}). Communicating dimensions where uncertainty is greatest is therefore uniformly safe, and the user never needs to leave part of her instruction budget unused in an optimal instruction set.

The use of guardrails also makes the values of communicating different instructions nonadditive. When two instructions do not backfire given the user's other instructions, giving either makes the other weakly more valuable: they are weak complements (Proposition~\ref{prop:helpful}). Intuitively, an instruction removes squared misalignment, and gives up part of the value of guardrail design. Once one instruction has been given, the value of guardrail design is already lower, so the other instruction gives up less of it. Complementarity also implies that, as one increases the instruction budget, the optimal instruction sets may not be nested: the best pair of instructions need not include the best single instruction (Example~\ref{ex:nonnest}).

When the user can choose the content of her instructions, she may gain by deliberately inducing large misalignment on a communicated dimension with little uncertainty, the kind of misalignment that makes communication backfire: the conflict is cheap to restrict and helps the guardrail rein in the remaining ones. For a given instruction set, inducing such misalignment can improve on truthful instructions exactly when the uncertainty on the least uncertain communicated dimension is below the user's loss under truthful instructions (Proposition~\ref{prop:truthsafe}(ii)). Truthful instructions are optimal for every misalignment on the uncommunicated dimensions exactly when the instruction set is uniformly safe (Proposition~\ref{prop:truthsafe}(i)). Communicating the most uncertain dimensions thus guarantees both that truthful instructions never backfire and that the user has nothing to gain from inducing misalignment.

In Section~\ref{sec:extensions}, we revisit two assumptions. First, we allow information to be correlated across dimensions. The optimal guardrail is still a single linear restriction whenever restriction is useful (Proposition~\ref{prop:robustgeneral}), but it may now restrict dimensions on which the AI is already aligned, because their actions help control conflicts on correlated dimensions. Every individual truthful instruction can then be harmful, so the user may optimally leave her instruction budget unused. Communication is uniformly safe exactly when the communicated and uncommunicated dimensions are uncorrelated and every direction within the communicated dimensions is at least as uncertain as every direction within the uncommunicated ones (Proposition~\ref{prop:safegeneral}). Second, we ask whether harmful communication is an artifact of the max--min criterion. It is not. For any known state distribution with the given moments, every instruction set that fails uniform safety under moment ambiguity admits misalignment vectors at which truthful communication strictly raises the user's optimal expected loss (Proposition~\ref{prop:largebias}).

The rest of the paper is organized as follows. We next review the literature. Section~\ref{sec:model} presents the model, and Section~\ref{sec:wall} characterizes robustly optimal guardrails. Section~\ref{sec:name} studies which preferences the user should communicate. Section~\ref{sec:harm} studies when communication hurts her, which instruction sets are uniformly safe, how instructions interact, and when she gains from strategic instructions. Section~\ref{sec:extensions} considers correlated information and known distributions, and concludes. Proofs and supplementary calculations appear in the appendices.

\subsection{Literature}

Our paper relates to three strands of literature. First, it contributes to a growing theoretical literature on human--AI interaction, in which papers differ in where misalignment comes from. In \citet{dworczaksmolin2026}, an AI adviser is truthful with a known probability and adversarial otherwise; \citet{fudenbergliang2026} also consider an AI that is either aligned or adversarial, but the designer assigns no probability to the two types. In \citet{alonso2026advice}, misalignment stems instead from the black-box nature of AI's recommendation rule: the human does not understand the signal structure and knows only that following its recommendations guarantees a minimum expected payoff. In \citet{bergemann2026}, the designer knows neither the AI's preferences nor its capabilities and must elicit the private information, and \citet{greenblatt2024} consider untrusted models that may intentionally subvert safety measures. In \citet{gaowolitzky2026}, misalignment is the bias that remains after training on a limited set of states and the main focus is how to correct biases by training. In our model, we abstract away from the black-box nature of the AI by letting the user know the AI's default preferences, and from the difficulty of training by assuming that the AI adopts whatever preferences she states. We focus on misalignment that persists only because of incompleteness of the communication.

Second, our analysis of guardrails relates to the literature on delegation that starts with \citet{holmstrom1977,holmstrom1984}. We depart from that literature by giving the principal the ability to change the agent's preferences in a limited number of dimensions. We believe this is a model assumption that only makes sense in the context of AI agents. Like \citet{frankel2014} and \citet{alonso2026}, we study multidimensional delegation under a max--min criterion. In their models, the principal evaluates delegation sets against the worst case over the agent's preferences, an internal uncertainty. Our user instead knows the AI's preferences and evaluates guardrails against the worst case over distributions of the state with a given mean and covariance, an external uncertainty. The closest Bayesian paper is \citet{frankel2016}, who derives optimal halfspaces under quadratic loss, constant bias, and i.i.d.\ Gaussian information and establishes their asymptotic optimality for large biases under general state distributions. With independent Gaussian states of unequal variances, however, his argument no longer applies and halfspaces may not be exactly optimal, which would make that Bayesian model hard to embed in ours. Our moment restrictions yield an exact solution at every level of misalignment and allow heterogeneous and correlated uncertainty; with equal and uncorrelated uncertainty, whenever restriction is optimal, its direction agrees with Frankel's Gaussian solution. Some of our analysis uses the convex indirect-utility approach of \citet{kleiner2025}, whose Bayesian analysis identifies conditions for a single budget to be optimal. External uncertainty has also been studied in one-dimensional delegation. \citet{jia2026} assumes that the principal knows only the mean of the state, and \citet{he2026priors} assume that the principal knows only the support. In both papers, the optimal rule is randomized, whereas in our multidimensional problem with a known mean and covariance, a deterministic halfspace or full discretion is optimal among all stochastic mechanisms.

Third, preference communication connects our paper to work on specifying and learning human objectives. \citet{hadfieldmenell2019} relate alignment to incomplete contracting, and \citet{cirl2016} model cooperative learning of a human's reward. \citet{park2026} balance the burden of preference questions against personalization when unspecified preferences can be inferred from population correlations.\footnote{\citet{kimbrough2026} experimentally study delegation through natural-language preference instructions and highlight difficulties in conveying preferences through short prompts.} Inferring preferences from imperfect human commands can also justify departing from them \citep{milli2017}. Our AI instead follows instructions literally and draws no inference about the user's preferences on other dimensions. Instructions therefore change the AI's objective, whereas in \citet{crawford1982} and \citet{dessein2002}, an informed agent's messages convey knowledge to the principal.

\section{Model}\label{sec:model}

A user delegates a multidimensional decision to a better-informed AI whose default preferences differ from hers. She can state her preferences on a limited number of dimensions and restrict the AI's actions with a guardrail. This section describes the environment and states her problem.

\paragraph{Notation.}
For $x\in\R^n$, $\norm{x}$ denotes the Euclidean norm. For $S\subseteq\cN:=\{1,\ldots,n\}$, $x_S$ denotes the subvector of $x$ with coordinates in $S$, and $V_S$ denotes the principal submatrix of a matrix $V$ with rows and columns in $S$.

\subsection{Environment}\label{sec:primitives}

\paragraph{Actions and preferences.}
A user (she) delegates a decision to an AI (it). The decision has $n$ dimensions, indexed by $\cN$, and an action is a vector $a\in\R^n$. The state is a vector $\theta\in\R^n$. By default, the AI wants to match the action to the state. The user wants the action to match $\theta+b$, where the constant vector $b\in\R^n$ reflects her personal preferences: on dimension~$i$, her ideal action exceeds the AI's default by $b_i$. We call $b$ the \emph{misalignment} between the AI's default preferences and hers. Both losses are quadratic.

\paragraph{Information and ambiguity.}
The AI privately observes $\theta$ before acting. The user does not observe $\theta$. She knows that it has mean zero and covariance matrix $V=\operatorname{diag}(v_1,\ldots,v_n)$, with $v_i>0$, but she does not know its distribution. The distributions consistent with her information form the ambiguity set
\begin{equation}\label{eq:ambiguity}
\cP(V):=\bigl\{F:\ \E_F\theta=0,\ \E_F[\theta\theta^{\top}]=V\bigr\}.
\end{equation}
The user's \emph{ex-ante ideal action}, the best action that does not depend on the state, is therefore $\E\theta+b=b$. We call the variance $v_i=\Var(\theta_i)$ the \emph{uncertainty} on dimension~$i$: it measures how much the user's ideal action on that dimension varies with information available to the AI. The components of $\theta$ are uncorrelated in the main model; Subsection~\ref{sec:correlation} discusses correlated information.

\subsection{Communication and guardrails}\label{sec:comm}

\paragraph{Communication.}
Besides designing the guardrail, the user can communicate her preferences by instructing the AI. An \emph{instruction} on dimension~$i$ states her preference on that dimension. She can give instructions on a set $C\subseteq\cN$ of at most $k$ dimensions, which we call her \emph{instruction set}, where $1\le k<n$ is her \emph{instruction budget}. Silence, $C=\varnothing$, is feasible, and we write $U=\cN\setminus C$ for the uncommunicated dimensions. In the main analysis, instructions are \emph{truthful}: on each communicated dimension, the user asks the AI to adopt her own objective. Subsection~\ref{sec:reports} lets her choose instructions that depart from her true preferences.

We assume that the AI follows instructions literally. That is, the AI adopts the requested corrections on the communicated dimensions, keeps its default objective on the other dimensions, and draws no inference about the user's preferences from her instruction set, from the instructions themselves, or from the guardrail. Therefore,
truthful instructions on $C$ leave the \emph{residual misalignment}
\begin{equation}\label{eq:residual}
d_i^C=0\quad(i\in C),\qquad d_j^C=b_j\quad(j\in U),
\end{equation}
and the AI's ideal action becomes $\theta+b-d^C$: the user's ideal action $\theta_i+b_i$ on each communicated dimension and its default $\theta_j$ on each other dimension. An instruction thus changes the AI's objective but not its information: the AI pursues the stated objective using everything it knows about the state.

\paragraph{Guardrails.}
The user also restricts the AI's actions to a nonempty closed set $D\subseteq\R^n$, which we call a \emph{guardrail}; in the language of the delegation literature, $D$ is a delegation set. The guardrail $D=\R^n$ grants \emph{full discretion}. Facing a guardrail $D$ with residual misalignment $d$, the AI chooses an action in $D$ closest to its ideal action $\theta+b-d$,\footnote{When several actions in $D$ are closest to $\theta+b-d$, the AI may choose any of them, provided its choice is measurable in $\theta$; our results do not depend on this selection.}
\[
a_D(\theta;d)\in\arg\min_{a\in D}\norm{a-(\theta+b-d)}^2.
\]

\paragraph{Timing.}\label{sec:timing}
The user chooses her instruction set and the guardrail jointly, so she can tailor the permitted actions to the conflicts she leaves uncommunicated. The timing is as follows:
\begin{enumerate}
\item The user chooses an instruction set $C$ with $|C|\le k$, states her preferences on its dimensions, and chooses a guardrail $D$.
\item The AI adopts the instructions, observes $\theta$, and chooses $a_D(\theta;d^C)$.
\item The user incurs the loss $\norm{a_D(\theta;d^C)-(\theta+b)}^2$.
\end{enumerate}

\subsection{The user's problem}\label{sec:problem}

Because the user does not know the distribution of $\theta$, she evaluates each choice by its worst-case expected loss over $\cP(V)$, as in \citet{gilboa1989}. For a residual misalignment $d$, her robust loss under an optimally chosen guardrail is
\begin{equation}\label{eq:Rdef}
R(d,V):=\inf_{D}\ \sup_{F\in\cP(V)}\ \E_F\norm{a_D(\theta;d)-(\theta+b)}^2,
\end{equation}
where $D$ ranges over nonempty closed subsets of $\R^n$. Only the gap $d$ between the two ideal actions matters: changing $b$ with $d$ fixed shifts both ideal actions by the same vector, and shifting each guardrail by that vector shifts the AI's choice by it as well, which leaves the user's loss unchanged under every distribution of $\theta$. Hence the value in~\eqref{eq:Rdef} depends on $d$ but not on $b$. The ambiguity set does not depend on the user's choices, although the worst-case distribution can. An instruction set $C$ therefore yields the loss $L(C):=R(d^C,V)$, and the user's problem is
\begin{equation}\label{eq:problem}
\min_{C\subseteq\cN,\ |C|\le k}\ L(C).
\end{equation}
An instruction set is \emph{optimal} if it solves~\eqref{eq:problem}. Theorem~\ref{thm:robust} characterizes $R(d,V)$ and shows that stochastic mechanisms do no better than the best guardrail.

\subsection{Discussion of the model}\label{sec:modeldiscussion}

\paragraph{A shopping assistant.}
To fix ideas, consider an AI assistant that buys goods for the user in $n$ categories. The action $a_i$ is the quantity bought in category~$i$, measured relative to the assistant's ex-ante default, and $\theta_i$ is the quantity the assistant would buy by default given its information about product quality and availability. The user wants $\theta_i+b_i$: the misalignment $b_i$ is the assistant's systematic shortfall or excess in category~$i$ relative to what she wants, which reflects her personal tastes, and $v_i$ measures how much the quantity she wants varies with that information. An instruction tells the assistant the user's preference in one category, and the instruction budget limits how many categories she can address. A guardrail limits the combinations of quantities the assistant may buy. For example, at fixed prices $p_i$, a spending limit $m$ is the halfspace $\sum_ip_ia_i\le m$.

\paragraph{The max--min criterion.}
We evaluate guardrails by their worst-case expected loss for three reasons. First, Bayesian optimal delegation is complex. Optimal delegation sets can have holes and curved boundaries that depend on fine details of the state distribution, and with several dimensions exact solutions are available only in special cases, such as i.i.d.\ Gaussian states \citep{frankel2016}. Second, the max--min criterion with a known mean and covariance removes this dependence. The optimal guardrail then responds only to the key features of the problem, the residual misalignment and the uncertainty on each dimension, and Theorem~\ref{thm:robust} gives it, together with the user's loss, in closed form up to a scalar that solves a single equation. This tractability is what allows us to compare instruction sets and study optimal communication. Third, the criterion suits the application. Workers increasingly carry out entire production tasks on their own with AI assistance, including parts in which they have little expertise. Such a worker has little basis for a detailed distribution over the circumstances she may face. Moreover, Subsection~\ref{sec:bayesian} shows that features that seem surprising in our model also appear in a standard Bayesian model. Thus, the max--min objective is a simplification tool that delivers similar qualitative insights.

\paragraph{The communication protocol.}
There are many ways to model incomplete communication between a human and an AI. We adopt a simple protocol with two features. First, the AI follows instructions literally. An alternative is to let the AI interpret instructions in equilibrium, inferring the user's preferences on other dimensions from what she says and what she leaves unsaid. Such interpretation is less natural for an AI, whose understanding of language is shaped by training and fixed before the interaction rather than adjusted to the user's communication strategy and whose objective is not intrinsically noncooperative.

Second, the user communicates dimension by dimension. If she could state her preference along an arbitrary combination of dimensions, a single instruction in the direction of $b$ would remove all misalignment. We view this restriction as reflecting natural semantic limits on instructions, which typically name a feature of a task, such as the price of a flight or its arrival time. The budget $k$ captures the user's limited attention or ability to articulate her preferences across these features. We see this protocol as a reasonable first step toward modeling incomplete communication with AI.

\section{Robustly optimal delegation}\label{sec:wall}
We first characterize the optimal guardrail for a given residual misalignment. This characterization then allows us to compare instruction sets through the conflicts they leave unresolved.

Fix the user's instructions, and let $d$ be the residual misalignment they leave. Under full discretion, the AI chooses $a=\theta+b-d$, using all its information but imposing loss $\norm{d}^2$ on the user. A guardrail can reduce this loss by limiting the AI's actions, at the cost of limiting its response to the state. We characterize when this trade-off favors restriction and which dimensions an optimal guardrail relies on. Write $\lambda(d,V)$, or simply $\lambda$, for the value of guardrail design: the reduction in loss relative to full discretion.

\begin{theorem}[Optimal delegation]\label{thm:robust}\label{cor:diagonal-delegation}
Define the ratio of misalignment to uncertainty by
\[
h(d)=\sum_i\frac{d_i^2}{v_i}.
\]
Set $\lambda=0$ if $h(d)\le1$; otherwise let $\lambda>0$ be the unique solution of
\[
\sum_i\frac{d_i^2}{v_i+\lambda}=1.
\]
The user's robust loss is
\begin{equation*}\tag{DL}\label{eq:R}
\begin{aligned}
R(d,V)&=\norm{d}^2-\lambda\\
&=\min_{\norm{u}\le1}\left[\norm{d}^2-(u^{\top}d)^2+\sum_i v_i u_i^2\right].
\end{aligned}
\end{equation*}
An optimal guardrail is:
\begin{enumerate}
\item[(i)] full discretion if $h(d)\le1$;
\item[(ii)] the halfspace
\[
D^*=\left\{a:\sum_i\frac{d_i}{v_i+\lambda}\,(a_i-b_i)\ge0\right\}
\]
if $h(d)>1$.
\end{enumerate}
No incentive-compatible stochastic mechanism improves on this value.\footnote{A stochastic mechanism assigns a lottery over actions to each reported ideal action. Incentive compatibility requires truthful reporting to minimize the AI's expected loss. Appendix~\ref{app:robust} defines this class formally.}
\end{theorem}

\begin{figure}[t]
\centering
\begin{tikzpicture}[scale=1.15]
  \fill[figblue!9] (-2.2,-2.2) -- (1.65,-2.2) -- (-1.65,2.2) -- (-2.2,2.2) -- cycle;
  \draw[figblue,line width=1pt] (-1.65,2.2) -- (1.65,-2.2)
    node[right,font=\scriptsize]{$u^{\top}(a-b)=0$};
  \node[figblue,font=\small] at (-1.5,-1.4) {$D$};
  \fill[figdark] (0,0) circle (1.3pt) node[right,font=\scriptsize]{$b$};
  \draw[figarrow,figgray] (0.9,-1.2) -- ++(-0.48,-0.36) node[left,font=\scriptsize]{$u$};
  \draw[figarrow,figgold] (-0.36,1.98) -- (-0.78,0.54);
  \node[figgold,font=\scriptsize,anchor=west] at (-0.5,1.2) {$d$};
  \draw[dashed,figdark,line width=0.5pt] (-0.36,1.98) -- (-1.08,1.44);
  \fill[figgreen] (-0.78,0.54) circle (1.7pt) node[below,font=\scriptsize]{$\theta+b$};
  \fill[figred] (-0.36,1.98) circle (1.7pt) node[above left,font=\scriptsize,inner sep=1pt]{$\theta+b-d$};
  \fill[figblue] (-1.08,1.44) circle (1.7pt) node[below left,font=\scriptsize,inner sep=1pt]{$a_D(\theta;d)$};
\end{tikzpicture}
\caption{\textbf{A linear guardrail.} The shaded halfspace $D=\{a:u^{\top}(a-b)\ge0\}$ is the guardrail, with direction $u$; its boundary passes through the user's ex-ante ideal action, $b$. For one state $\theta$, the point $\theta+b$ is the user's ideal action and the point $\theta+b-d$ is the AI's ideal action; the arrow from the second to the first is the residual misalignment $d$. The dashed segment joins the AI's ideal action to the nearest permitted action $a_D(\theta;d)$, which the AI chooses.}
\label{fig:cap}
\end{figure}
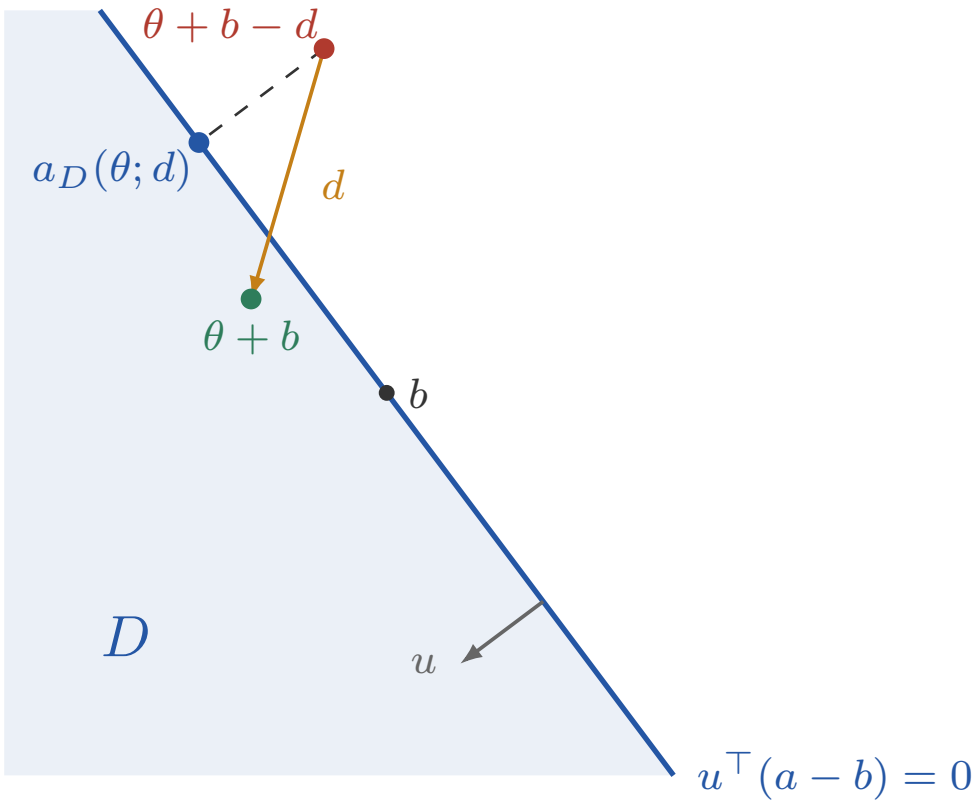

\paragraph{What a linear guardrail does.}
A \emph{linear guardrail} is a halfspace: it bounds a weighted sum of the AI's actions. The optimal one sets the bound at the level attained by the user's ex-ante ideal action. When restriction is useful, one joint bound lets the AI trade off actions instead of meeting a separate limit on every dimension. Figure~\ref{fig:cap} shows how such a guardrail acts in one state: when the AI's ideal action lies outside the guardrail, the AI chooses the nearest permitted action, which lies on the boundary.

 Consider a unit direction $u$, oriented so that $u^{\top}d\ge0$, and the halfspace $D=\{a:u^{\top}(a-b)\ge0\}$. When the guardrail binds, it holds the action along $u$ at the level of the user's ex-ante ideal action and leaves the components of the AI's ideal action orthogonal to $u$ unchanged. Thus the misalignment along the boundary remains, while the action in the restricted direction no longer responds to the state. Projection onto the halfspace gives
\[
\E_F\norm{a_D(\theta;d)-(\theta+b)}^2
\le \norm{d}^2-(u^{\top}d)^2+u^{\top}Vu
\qquad\text{for every }F\in\cP(V).
\]
The first two terms give the \emph{loss from remaining uncontrolled misalignment}, the squared length of the misalignment left along the boundary. The last term is the \emph{information cost of restriction}, measured by the variance of the user's ideal action in the restricted direction. Their sum equals expected loss when the guardrail binds almost surely and is an upper bound otherwise. A joint guardrail can therefore control conflicts on several dimensions while limiting the AI's use of information in only one direction; movements along the boundary remain available.

\paragraph{When to restrict.}
A direction offers a positive reduction in the bound relative to full discretion exactly when $(u^{\top}d)^2>u^{\top}Vu$: the squared misalignment controlled must exceed the information cost. By Cauchy--Schwarz,
\[
\max_{u\ne0}\frac{(u^{\top}d)^2}{u^{\top}Vu}=h(d),
\]
so restriction is strictly beneficial exactly when the ratio of misalignment to uncertainty, $h(d)$, exceeds one. Otherwise full discretion is optimal; at $h(d)=1$, other guardrails can tie with it.

Joint restriction can be worthwhile even when no dimension warrants restriction on its own. If all dimensions have misalignment $d_1\ne0$ and uncertainty $v_1$, the guardrail in the common direction of misalignment controls squared misalignment $nd_1^2$ at information cost $v_1$. Restriction therefore helps whenever $nd_1^2>v_1$, even if $d_1^2\le v_1$.

\paragraph{The optimal direction.}\label{sec:divlabour}
When $\lambda>0$, the user chooses the unit direction that maximizes the squared misalignment controlled less the information cost of restriction, $(u^{\top}d)^2-u^{\top}Vu$. The optimal direction $u^*$ is proportional to
\[
\left(\frac{d_1}{v_1+\lambda},\ldots,\frac{d_n}{v_n+\lambda}\right)^{\top},
\]
oriented so that $u^{*\top}d>0$. The optimal guardrail is $D^*=\{a:u^{*\top}(a-b)\ge0\}$. Its direction balances the loss from remaining uncontrolled misalignment against the information cost of restriction: facing the misalignment reduces the first, while tilting toward dimensions with less uncertainty reduces the second. For two dimensions with nonzero misalignment,
\[
\frac{|u_i^*|}{|u_j^*|}
=\frac{|d_i|}{|d_j|}\frac{v_j+\lambda}{v_i+\lambda}.
\]
Holding the misalignment vector and the uncertainty on the other dimensions fixed, a higher $v_i$ strictly lowers this ratio throughout the active-guardrail region, including the induced change in $\lambda$ (Appendix~\ref{app:calculus}). Restriction therefore places less relative weight on a dimension where the user's ideal action varies more with the AI's information.

\begin{figure}[t]
\centering
\begin{tikzpicture}
\begin{axis}[figstyle, name=panA, axis equal image, width=5.2cm,
  xmin=-2.3, xmax=2.3, ymin=-2.5, ymax=2.5, xtick={-2,-1,0,1,2}, ytick={-2,-1,0,1,2},
  xlabel={$a_1-b_1$}, ylabel={$a_2-b_2$}, title={(a) a guardrail facing $d$},
]
  \path[fill=figgreen,fill opacity=0.12] (axis cs:0.2639,-2.5000) -- (axis cs:2.3000,-2.5000) -- (axis cs:2.3000,-0.0639) -- (axis cs:-0.2639,2.5000) -- (axis cs:-2.3000,2.5000) -- (axis cs:-2.3000,0.0639) -- cycle;
  \addplot[forget plot,figgreen,line width=0.5pt] coordinates {(2.3000,-0.0639) (-0.2639,2.5000)};
  \addplot[forget plot,figgreen,line width=0.5pt] coordinates {(0.2639,-2.5000) (-2.3000,0.0639)};
  \addplot[forget plot,figgray,dashed,line width=0.4pt] coordinates {(-2.3000,-2.3000) (2.3000,2.3000)};
  \addplot[forget plot,figdark,line width=0.6pt,domain=0:360,samples=121,smooth] ({cos(x)},{2*sin(x)});
  \addplot[forget plot,figblue,line width=1.0pt] coordinates {(2.3000,-2.3000) (-2.3000,2.3000)};
  \draw[figgreen!70!black,line width=0.9pt,{Latex[length=1.3mm]}-{Latex[length=1.3mm]}] (axis cs:0,0) -- (axis cs:-1.1180,-1.1180);
  \addplot[forget plot,figarrow,figgray,line width=0.7pt] coordinates {(0,0) (1,1)};
  \addplot[forget plot,figarrow,figgold,line width=1.4pt] coordinates {(0,0) (1.0000,1.0000)};
  \node[figdark,font=\scriptsize,anchor=south] at (axis cs:1,1.05) {$d$};
  \node[figgray,font=\scriptsize,anchor=north west] at (axis cs:1.450,1.450) {$u$};
\end{axis}
\begin{axis}[figstyle, name=panB, at={(panA.right of south east)}, xshift=0.8cm, axis equal image, width=5.2cm,
  xmin=-2.3, xmax=2.3, ymin=-2.5, ymax=2.5, xtick={-2,-1,0,1,2}, ytick={-2,-1,0,1,2},
  xlabel={$a_1-b_1$}, title={(b) the optimal guardrail},
  legend style={at={(1.08,0.5)},anchor=west,row sep=2pt},
]
  \path[fill=figgreen,fill opacity=0.12] (axis cs:-0.4121,-2.5000) -- (axis cs:1.9260,-2.5000) -- (axis cs:0.4121,2.5000) -- (axis cs:-1.9260,2.5000) -- cycle;
  \addplot[forget plot,figgreen,line width=0.5pt] coordinates {(1.9260,-2.5000) (0.4121,2.5000)};
  \addplot[forget plot,figgreen,line width=0.5pt] coordinates {(-0.4121,-2.5000) (-1.9260,2.5000)};
  \addplot[forget plot,figgray,dashed,line width=0.4pt] coordinates {(-2.3000,-0.6964) (2.3000,0.6964)};
  \addplot[forget plot,figdark,line width=0.6pt,domain=0:360,samples=121,smooth] ({cos(x)},{2*sin(x)});
  \addplot[forget plot,figblue,line width=1.0pt] coordinates {(0.7569,-2.5000) (-0.7569,2.5000)};
  \draw[figgreen!70!black,line width=0.9pt,{Latex[length=1.3mm]}-{Latex[length=1.3mm]}] (axis cs:0,0) -- (axis cs:-1.0709,-0.3242);
  \addplot[forget plot,figarrow,figgray,line width=0.7pt] coordinates {(0,0) (1,1)};
  \addplot[forget plot,figarrow,figgold,line width=1.4pt] coordinates {(0,0) (1.1934,0.3613)};
  \addplot[forget plot,figarrow,figred,line width=1.4pt] coordinates {(1.1934,0.3613) (1,1)};
  \addplot[forget plot,figdark,line width=0.35pt] coordinates {(1.0881,0.3294) (1.0562,0.4347) (1.1615,0.4666)};
  \node[figdark,font=\scriptsize,anchor=south] at (axis cs:1,1.05) {$d$};
  \node[figgray,font=\scriptsize,anchor=north west] at (axis cs:-2.25,-0.72) {$u^{*}$};
  \addlegendimage{legend image code/.code={\draw[figgray,line width=0.7pt,-{Latex[length=1.4mm]}] (0cm,0cm) -- (0.5cm,0cm);}}
  \addlegendentry{misalignment $d$}
  \addlegendimage{legend image code/.code={\draw[figgold,line width=1.4pt,-{Latex[length=1.4mm]}] (0cm,0cm) -- (0.5cm,0cm);}}
  \addlegendentry{\shortstack[l]{controlled\\misalignment}}
  \addlegendimage{legend image code/.code={\draw[figred,line width=1.4pt,-{Latex[length=1.4mm]}] (0cm,0cm) -- (0.5cm,0cm);}}
  \addlegendentry{\shortstack[l]{remaining uncontrolled\\misalignment}}
  \addlegendimage{legend image code/.code={\draw[figgreen!70!black,line width=0.9pt,{Latex[length=1.2mm]}-{Latex[length=1.2mm]}] (0cm,0cm) -- (0.5cm,0cm);}}
  \addlegendentry{\shortstack[l]{uncertainty in\\restricted direction}}
  \addlegendimage{legend image code/.code={\draw[figblue,line width=1.0pt] (0cm,0cm) -- (0.5cm,0cm);}}
  \addlegendentry{guardrail boundary}
\end{axis}
\end{tikzpicture}
\caption{\textbf{Misalignment controlled and uncertainty along the restricted direction}, for $V=\operatorname{diag}(1,4)$ and $d=(1,1)$. The axes measure actions relative to the user's ex-ante ideal action $b$. Panel~(a) uses the direction $u=d/\norm{d}$; panel~(b) uses the optimal direction $u^{*}$. The ellipse $\{x:x^{\top}V^{-1}x\le1\}$ represents the covariance matrix. The dashed line gives the guardrail's direction, and the blue line its boundary. The controlled misalignment is the projection of $d$ onto that direction; the red arrow shows the remaining uncontrolled misalignment along the boundary. The shaded strip lies between the ellipse's supporting lines perpendicular to the direction; its half-width, shown by the green arrow, is $\sqrt{u^{\top}Vu}$. The squared length of the red arrow gives the loss from remaining uncontrolled misalignment, and the squared length of the green arrow gives the information cost of restriction. For both guardrails shown, these components sum to total worst-case loss.}
\label{fig:guardrail}
\end{figure}
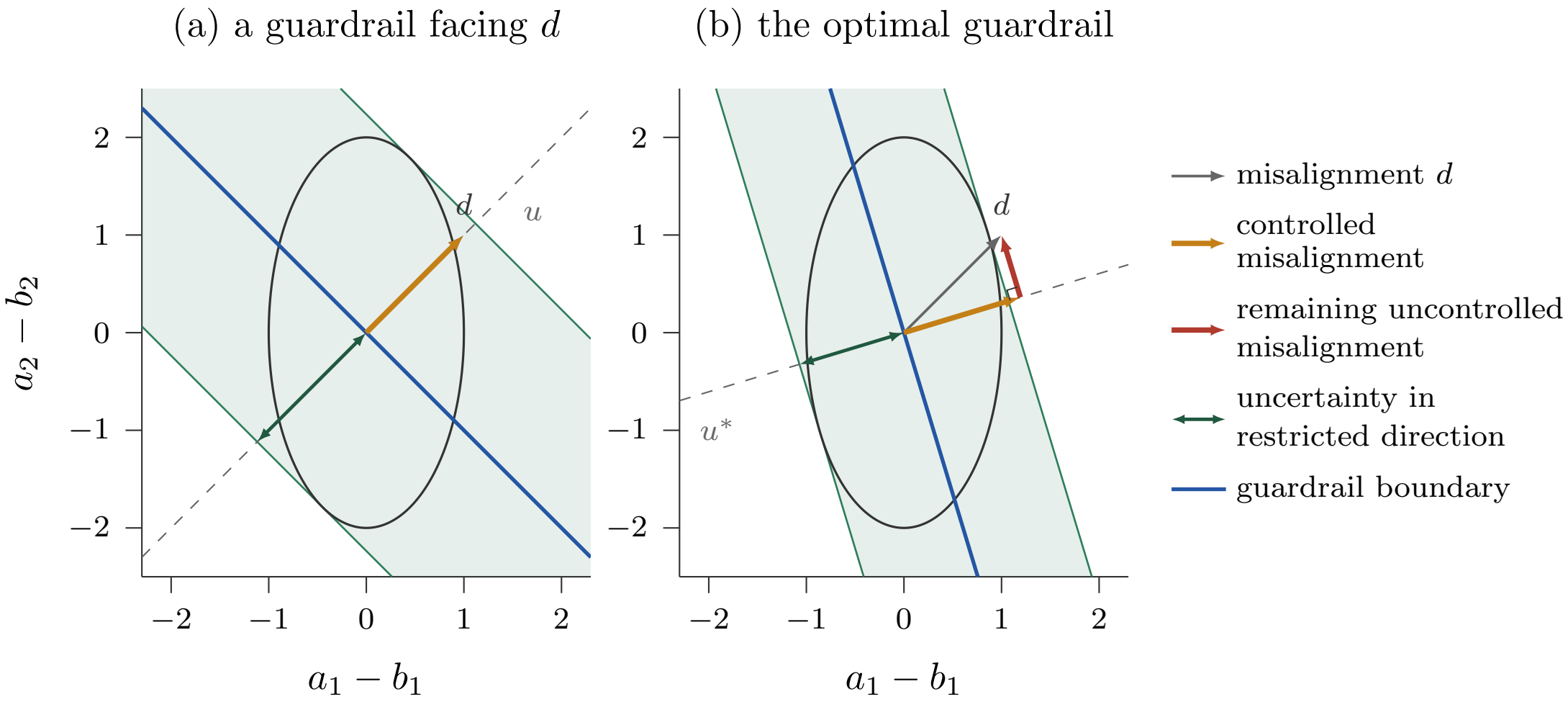

Figure~\ref{fig:guardrail} illustrates how the guardrail balances the loss from remaining uncontrolled misalignment against the information cost of restriction. Under full discretion, the user incurs loss $2$, entirely due to misalignment. In panel~(a), the guardrail faces the misalignment directly. The loss from remaining uncontrolled misalignment is zero, but the information cost is $2.5$, so this guardrail increases the user's worst-case loss. In panel~(b), the optimal guardrail puts more weight on the less uncertain first dimension. This leaves a loss of approximately $0.45$ from remaining uncontrolled misalignment but lowers the information cost to approximately $1.25$. Total worst-case loss falls to $1.70$. The user accepts some remaining uncontrolled misalignment because the reduction in information cost more than compensates for it.

Our characterization matches the guardrail direction in \citet{frankel2016} when uncertainty is equal across dimensions and determines optimal weights when it differs. He shows that a halfspace facing the misalignment is optimal under a known i.i.d.\ Gaussian distribution. Under moment ambiguity, our guardrail faces the misalignment with equal uncertainty whenever restriction is worthwhile. It then coincides with the halfspace that he calls the mean half-space, whose boundary passes through the ex-ante ideal action. For unequal uncertainty at finite misalignment, his paper does not characterize exact optimal delegation; our weights $d_i/(v_i+\lambda)$ give an exact prescription under moment ambiguity.\footnote{For unequal uncertainty and a fixed number of decisions, \citet[Proposition~8]{frankel2016} provides only an asymptotic optimality guarantee: for any fixed state distribution with finite second moments, the halfspace facing the misalignment, with boundary through the ex-ante ideal action, is asymptotically optimal as the misalignment grows proportionally. Our characterization gives exact optimal delegation at every finite level of misalignment under moment ambiguity, and our optimal guardrail converges to the same halfspace in that limit (Appendix~\ref{app:severe}).} The optimal guardrail places more weight, relative to misalignment, on dimensions where restriction has a lower information cost, even when this increases the loss from remaining uncontrolled misalignment.

\paragraph{Why no other guardrail does better.}
Allowing actions strictly inside the guardrail never hurts the user. In the restricted direction, the AI's ideal action falls short of the user's, so whenever it lies strictly inside the guardrail she would prefer an action even further inside. Forcing the AI onto the boundary would then move the action further from her ideal.

A curved boundary would restrict different directions in different parts of the decision space. Whether this helps depends on where the state distribution places weight, which the user's moment information does not fully determine. For a halfspace, the known misalignment vector and covariance suffice to bound the user's loss. The ambiguity set includes a distribution under which the guardrail binds in every state and incentive compatibility prevents any mechanism from reducing expected loss below that of the halfspace. Because the halfspace also guarantees this loss bound under every admissible distribution, it is robustly optimal (Appendix~\ref{app:robust}). If the user also knows that information is independent across dimensions, the same guardrail remains optimal among linear guardrails and her loss is unchanged (Online Appendix~\ref{app:independence}).

\paragraph{Implications for communication.}
The optimal guardrail places no weight on a dimension where the AI is already aligned: restricting that dimension would sacrifice information without controlling any misalignment. Under uncorrelated information, this gives an exact reduction to the dimensions with residual conflict.

\begin{corollary}[Aligned dimensions are unrestricted]\label{cor:unbiased}
Let $T=\{i:d_i\neq0\}$ be the dimensions with nonzero residual misalignment. Then $\lambda(d,V)=\lambda(d_T,V_T)$ and $R(d,V)=R(d_T,V_T)$, where both are zero if $T$ is empty. Moreover, the optimal halfspace $D^*$ places no weight on a dimension $i$ with $d_i=0$. On every such dimension, the AI's action equals the user's ideal action, $a_i=\theta_i+b_i$, in every state, whether the user grants full discretion or imposes the optimal halfspace.
\end{corollary}

A truthful instruction thus removes its dimension from the remaining delegation problem. Its value depends on how the user can control the conflicts left on the other dimensions, which is the basis for choosing what to communicate in Section~\ref{sec:name}. This reduction relies on uncorrelated information: with correlation, an aligned action can help control conflict elsewhere, so the optimal guardrail may also restrict aligned dimensions (Subsection~\ref{sec:correlation}).

\section{Which preferences to communicate}\label{sec:name}

With a limited instruction budget, the user must decide which dimensions to communicate, taking account of how the guardrail will handle the misalignment that remains. Truthful instructions remove the communicated dimensions from the delegation problem (Corollary~\ref{cor:unbiased}). Writing $U=\cN\setminus C$, the loss from instruction set $C$ is
\begin{equation}\label{eq:agenda-loss}
L(C)=R(b_U,V_U).
\end{equation}
We first establish the benchmark without guardrails, then study how optimal guardrails change communication priorities.

\subsection{The benchmark without guardrails}\label{sec:benchmark}

Suppose first that the user grants full discretion. All residual misalignment then enters the AI's action directly, and the AI's information plays no role in the choice of instruction set.

\begin{proposition}[Communication without guardrails]\label{prop:benchmark}
Under imposed full discretion, the loss from instruction set $C$ is
\[
\sum_{i\notin C}b_i^2.
\]

Communicating an additional dimension $j\notin C$ therefore reduces the loss by $b_j^2$. Hence:
\begin{enumerate}
\item[(i)] no instruction raises the loss;
\item[(ii)] the reductions in loss are additive: communicating a set $S$ of additional dimensions disjoint from $C$ reduces the loss by $\sum_{i\in S}b_i^2$;
\item[(iii)] the reduction in loss from an instruction does not depend on the uncertainty on any dimension:
for every budget $k$, communicating the $k$ dimensions with the largest misalignment magnitudes $|b_i|$ is optimal.
\end{enumerate}
\end{proposition}

Under full discretion, an instruction matters only through the misalignment it removes. With a guardrail, each correction also changes how the remaining conflicts are controlled.

\subsection{Communication priorities}\label{sec:asym}\label{sec:value}

A correction changes not only the residual misalignment but also the value of guardrail design. For $i\notin C$, the benefit of adding dimension $i$ to instruction set $C$ is
\begin{equation}\label{eq:Delta}
\Delta_i(C):=L(C)-L(C\cup\{i\})
=b_i^2-\bigl[\lambda(d^C,V)-\lambda(d^{C\cup\{i\}},V)\bigr].
\end{equation}
The first term is the squared misalignment removed. The bracketed term is the reduction in the value of guardrail design, which is nonnegative, so the benefit never exceeds $b_i^2$. Nor does it exceed $v_i$. Instead of giving the instruction, the user can fix the action on dimension~$i$ at her ex-ante ideal action and use, on the other dimensions, the guardrail that would be optimal after the instruction. This costs her an additional $v_i$, whatever the misalignment (Lemma~\ref{lem:bound} in Appendix~\ref{app:comm}). Hence
\begin{equation}\label{eq:bound}
\Delta_i(C)\le\min\{b_i^2,\,v_i\}.
\end{equation}
A guardrail can thus stand in for an instruction, at a cost set by the uncertainty on the dimension and not by the size of the misalignment. Unlike in the benchmark (Proposition~\ref{prop:benchmark}(iii)), the uncertainty on a dimension therefore limits what an instruction on it is worth.

We call the instruction on $i$ \emph{beneficial} relative to $C$ if $\Delta_i(C)>0$ and \emph{weakly beneficial} if $\Delta_i(C)\ge0$. We use the same terms for communicating a set $S$ of additional dimensions, comparing $L(C\cup S)$ with $L(C)$, and we say \emph{relative to silence} when $C=\varnothing$.

Being beneficial and receiving priority are different comparisons. A beneficial instruction improves on the current instruction set; choosing which preference to communicate also requires comparing that gain with what other instructions can achieve. The following example makes this distinction concrete.

\begin{example}[Misalignment and uncertainty]\label{ex:interval}\label{ex:backfire}
There are three dimensions and
\begin{equation*}
b=(\sqrt{x},1,1)^{\top},\qquad
V=\operatorname{diag}(3/2,4,t),\qquad
x\ge0,\quad t>0.
\end{equation*}
The parameters are the squared misalignment $x$ on dimension~1 and the uncertainty $t$ on dimension~3. The budget is one instruction unless stated otherwise.
\end{example}

We write $L_0(x,t)$ for the optimized loss under silence and $L_i(x,t)$ for the optimized loss after communicating dimension~$i$, suppressing arguments held fixed. Each loss allows the user to choose the best guardrail or full discretion. Online Appendix~\ref{app:thresholds} gives the calculations.

First set $x=3$ and $t=4$. Without guardrails, the user would communicate dimension~1, whose squared misalignment is $3$, rather than dimension~2 or~3, whose squared misalignment is $1$. With guardrails, leaving dimension~1 uncommunicated is useful: its low uncertainty makes it inexpensive to restrict, and a guardrail that relies on it also controls the conflicts on the other dimensions.\footnote{For $t=4$, the optimal guardrail under silence is
\begin{equation*}
\frac{\sqrt{x}}{3/2+\lambda_0(x)}\,(a_1-\sqrt{x})
+\frac{a_2+a_3-2}{4+\lambda_0(x)}\ge0,
\qquad x>\tfrac34,
\end{equation*}
where $\lambda_0(x)=x+2-L_0(x,4)$ is the value of guardrail design.}

At these parameters, restriction under silence reduces loss by about $2.76$. Communicating dimension~1 removes a squared misalignment of $3$ but gives up this entire value of guardrail design, so its net benefit is about $0.24$. Communicating dimension~2 removes a squared misalignment of $1$ but gives up only about $0.67$ of the value of guardrail design, so its net benefit is about $0.33$. Both instructions improve on silence, but the user prefers dimension~2, or equivalently dimension~3: correcting the smaller misalignment produces the larger improvement.

Without guardrails, the more misaligned dimension always has priority (Proposition~\ref{prop:benchmark}(iii)). The example also shows why larger misalignment alone need not give a dimension priority once the user designs a guardrail.

We next ask how a change in a dimension's uncertainty or the magnitude of its misalignment affects whether it is optimal to communicate that dimension, holding everything else fixed.

\begin{proposition}[Changes in uncertainty and misalignment]\label{prop:selection}
Fix a dimension $i$ and a budget $1\le k<n$.
\begin{enumerate}
\item[(i)] Hold the misalignment vector and the uncertainty on the other dimensions fixed. If some optimal instruction set contains $i$ at uncertainty $v_i$, then some optimal instruction set contains $i$ at every $v_i'>v_i$.
\item[(ii)] Hold $V$ and $b_j$, $j\ne i$, fixed, and vary $x=b_i^2\ge0$. The set
\[
\{x\ge0:\text{some optimal instruction set contains }i\}
\]
is an interval, possibly empty, bounded, or unbounded, including all endpoint ties.
\item[(iii)] Let $v_i^*$ be the smallest loss achievable on the other dimensions with at most $k-1$ instructions. This cutoff is independent of $b_i$ and $v_i$. The interval in part~(ii) is bounded if $v_i<v_i^*$ and unbounded if $v_i>v_i^*$.
\end{enumerate}
\end{proposition}

Part~(i) reflects the substitution between instructions and guardrails behind the bound~\eqref{eq:bound}. Greater uncertainty favors communication because an instruction set that contains dimension~$i$ has a loss independent of $v_i$: the communicated dimension drops out of the guardrail (Corollary~\ref{cor:unbiased}). Instruction sets that leave it uncommunicated become weakly more costly as $v_i$ rises, since restriction then discards more information. If communicating $i$ is optimal, it therefore remains optimal when $v_i$ rises.

Larger misalignment does not have the same effect, because of how the guardrail treats a large conflict on an uncommunicated dimension. As the misalignment on $i$ grows, the guardrail places more of its weight on that dimension and holds the AI far from its ideal action there. The AI then gives way on the other dimensions, as if it were less misaligned there. The user's loss on all uncommunicated dimensions together approaches $v_i$: beyond the information given up on dimension~$i$, the other conflicts cost her nothing. The best achievable loss without the instruction can therefore first rise and then fall as the misalignment grows, whereas the loss with the instruction does not depend on $b_i$. This is why communicating $i$ can be optimal only on an interval of misalignment, as part~(ii) states: at small misalignment the instruction may be better spent on another dimension, and at large misalignment the conflict may be better left to the guardrail.

Part~(iii) compares the two losses when the misalignment is large. With the instruction, the loss is $v_i^*$: the instruction removes the misalignment on $i$ and leaves at most $k-1$ instructions for the other dimensions. Without it, the loss approaches $v_i$. At sufficiently large misalignment, the user therefore leaves $i$ uncommunicated if $v_i<v_i^*$ and communicates it if $v_i>v_i^*$. In particular, a dimension more uncertain than every other is not dropped as its misalignment grows: the loss on the other dimensions cannot exceed their greatest uncertainty (Lemma~\ref{cor:ball}), so $v_i>v_i^*$.

\begin{figure}[t]
\centering
\begin{tikzpicture}
\begin{axis}[figstyle, name=intA,
  width=6.3cm, height=4.6cm,
  xmin=0, xmax=6, ymin=0.6, ymax=2.9,
  xtick={0,1,2,3,4,5,6}, ytick={1,1.5,2,2.5},
  xlabel={uncertainty on dimension~3, $t$}, ylabel={worst-case loss},
  title={(a) uncertainty on dimension 3, $x=3$},
  legend style={at={(0.98,0.03)},anchor=south east,fill=white,fill opacity=0.85,
                text opacity=1,draw=none},
]
  \addplot[figblue,line width=1.0pt,smooth] coordinates {
    (0.020,1.4188) (0.160,1.4689) (0.300,1.5169) (0.440,1.5628) (0.580,1.6066)
    (0.720,1.6485) (0.860,1.6885) (1.000,1.7267) (1.304,1.8039) (1.508,1.8515)
    (1.713,1.8960) (1.917,1.9377) (2.121,1.9766) (2.325,2.0131) (2.529,2.0473)
    (2.733,2.0794) (2.938,2.1095) (3.142,2.1377) (3.346,2.1643) (3.550,2.1894)
    (3.754,2.2130) (3.958,2.2352) (4.163,2.2562) (4.367,2.2761) (4.571,2.2949)
    (4.775,2.3127) (4.979,2.3296) (5.183,2.3456) (5.388,2.3609) (5.592,2.3754)
    (5.796,2.3892) (6.000,2.4023)};
  \addlegendentry{silence}
  \addplot[figgreen,line width=1.0pt,dotted,domain=0:4/3,samples=81,smooth]
    {(x+6-sqrt((x-4)^2+4))/2};
  \addlegendentry{dimension 1}
  \addplot[figgreen,line width=1.0pt,dotted,forget plot,domain=4/3:6,samples=2] {2};
  \addplot[figred,line width=1.0pt,dashed,domain=0:6,samples=121,smooth]
    {(x+11/2-sqrt((x+1/2)^2+12))/2};
  \addlegendentry{dimension 2}
  \addplot[figgold,line width=1.0pt,dashdotted,domain=0:6,samples=2] {(19-sqrt(129))/4};
  \addlegendentry{dimension 3}
  \addplot[forget plot,only marks,mark=*,mark size=1.2pt,figdark]
    coordinates {(0.4347,1.1733) (1.7821,1.9105) (4,1.9105)};
\end{axis}
\begin{axis}[figstyle, name=intB, at={(intA.right of south east)}, xshift=1.2cm,
  width=6.3cm, height=4.6cm,
  xmin=0, xmax=8, ymin=0.6, ymax=2.9,
  xtick={0,1,2,4,6,8}, ytick={1,1.5,2,2.5},
  xlabel={squared misalignment on dimension~1, $x$},
  title={(b) squared misalignment on dimension~1, $t=4$},
  legend style={at={(0.98,0.98)},anchor=north east,fill=white,fill opacity=0.85,
                text opacity=1,draw=none},
]
  \path[fill=figblue,fill opacity=0.10] (axis cs:1,0.6) rectangle (axis cs:2,2.9);
  \addplot[figblue,line width=1.0pt,domain=0:0.75,samples=2] {x+2};
  \addlegendentry{silence}
  \addplot[figblue,line width=1.0pt,forget plot,domain=0.75:8,samples=151]
    {(2*x+15-sqrt(4*x*x+36*x+1))/4};
  \addplot[figgreen,line width=1.0pt,dotted,domain=0:8,samples=2] {2};
  \addlegendentry{dimension 1}
  \addplot[figred,line width=1.0pt,dashed,domain=0:1.125,samples=2] {x+1};
  \addlegendentry{dimension 2 or 3}
  \addplot[figred,line width=1.0pt,dashed,forget plot,domain=1.125:8,samples=151]
    {(2*x+13-sqrt(4*x*x+28*x+9))/4};
  \addplot[forget plot,only marks,mark=*,mark size=1.2pt,figdark]
    coordinates {(1,2) (2,2) (6,2)};
\end{axis}
\end{tikzpicture}
\caption{\textbf{Communication priorities in Example~\ref{ex:interval}.} Each curve shows the worst-case loss under silence or after communicating the indicated dimension, with the guardrail reoptimized. An instruction is beneficial where its curve lies below silence; the lowest curve identifies the optimal choice. (a)~With $x=3$, the uncertainty $t$ on dimension~3 varies. (b)~With $t=4$, the squared misalignment $x=b_1^2$ varies; communicating dimension~2 or~3 gives the same loss. The shaded interval is where dimension~1 is optimal. Dots mark intersections between loss curves, including comparisons with silence.}
\label{fig:interval}
\end{figure}
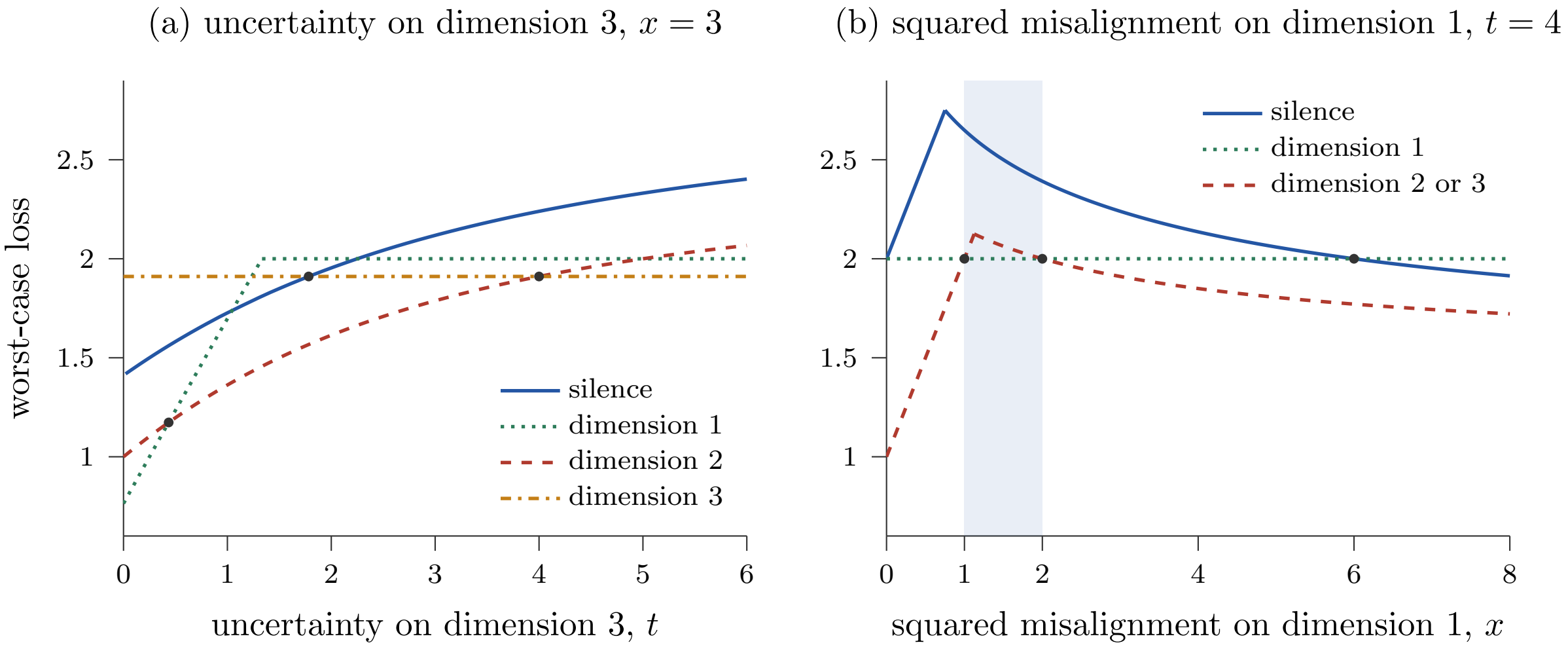

\paragraph{Example~\ref{ex:interval} continued: communication priorities.}
We now vary the parameters of the example one at a time. Figure~\ref{fig:interval}(a) fixes $x=3$ and varies the uncertainty $t$ on dimension~3. Panel~(b) fixes $t=4$ and varies the squared misalignment $x$ on dimension~1. Each curve allows the guardrail to be reoptimized, so the lowest curve identifies the optimal instruction; silence is never optimal in either panel.

In panel~(a), the flat loss curve for communicating dimension~3 becomes lowest at $t=4$, where it ties with dimension~2, and is uniquely lowest for $t>4$. This illustrates why greater uncertainty on a dimension favors communicating it, as Proposition~\ref{prop:selection}(i) shows.

In panel~(b), the constant loss curve $L_1=2$ is lowest exactly for $1\le x\le2$, with ties at the endpoints. For $x<1$, dimensions~2 and~3 have both larger misalignment and greater uncertainty; for $x>2$, the user leaves the most misaligned dimension uncommunicated. This bounded optimality interval illustrates Proposition~\ref{prop:selection}(ii).

When a dimension has both larger misalignment and more uncertainty, as dimensions~2 and~3 do for $x<1$, an optimal instruction set can give it priority over a dimension with less of each.

\begin{proposition}[Larger misalignment and more uncertainty]\label{prop:exchange}
Fix a budget $1\le k<n$ and distinct dimensions $i$ and $j$ with $|b_i|\ge|b_j|>0$ and $v_i\ge v_j$. If an optimal instruction set contains $j$ but not $i$, then replacing $j$ with $i$ gives another optimal instruction set. If both inequalities are strict, no optimal instruction set contains $j$ but not $i$.
\end{proposition}

Greater uncertainty raises the information cost of restriction, while larger misalignment raises the loss from leaving a dimension unrestricted. The proposition ranks dimensions when both considerations favor correcting the same one. Its comparison starts from an optimal instruction set: because the user can omit an instruction, the instruction being replaced must already be weakly beneficial given the other instructions. This is also why Proposition~\ref{prop:selection}(ii) does not overturn the ranking: the loss from leaving $i$ uncommunicated falls as its misalignment grows only if $v_i$ is below the information cost of restriction, and then so is $v_j\le v_i$, so that the instruction on $j$ is not weakly beneficial.

Two special cases follow, in which one characteristic is the same across dimensions.

\begin{corollary}[Equal misalignment or equal uncertainty]\label{cor:equal}
Fix a budget $1\le k<n$.
\begin{enumerate}
\item[(i)] If all dimensions have the same nonzero misalignment, an optimal instruction set consists of the $k$ most uncertain dimensions.
\item[(ii)] If all dimensions have the same uncertainty, an optimal instruction set consists of the $k$ dimensions with the largest misalignment magnitudes $|b_i|$.
\end{enumerate}
\end{corollary}

With equal misalignment, the user can optimally communicate the most uncertain dimensions, whereas without guardrails every instruction set of size $k$ is optimal. With equal uncertainty, communicating the $k$ most misaligned dimensions remains optimal, as in the benchmark. Guardrails can create additional ties in this case: the loss $R(d,vI)=\min\{\norm{d}^2,v\}$ depends on the total squared residual misalignment only up to the common uncertainty $v$.

\paragraph{Uncertainty on other dimensions.}
Proposition~\ref{prop:exchange} does not rank two dimensions when one has larger misalignment and the other more uncertainty. Panel~(a) of Figure~\ref{fig:interval} shows that a third dimension can then decide between them: changing uncertainty on dimension~3 changes the choice between dimensions~1 and~2, even though the misalignment and uncertainty on those two dimensions remain fixed. As $t$ rises past $t_0=(17-\sqrt{69})/20\approx0.43$, the optimal instruction switches from dimension~1 to dimension~2. When $t$ is small, communicating dimension~1 leaves a guardrail that can rely on dimension~3. As $t$ rises, that restriction becomes more costly. Communicating dimension~2 instead leaves dimension~1 available for restriction. Priorities therefore depend on the conflicts that each possible instruction leaves behind.

The same reasoning applies to comparisons of two fixed instruction sets. Let $u^C$ and $u^{C'}$ denote the optimal directions for the two instruction sets, normalized to unit length when restriction is active and set to zero under full discretion. Away from full-discretion boundaries, the envelope theorem gives $\partial L(C)/\partial v_\ell=(u_\ell^C)^2$, and hence
\begin{equation}\label{eq:agenda-expertise-comparison}
\frac{\partial}{\partial v_\ell}
\bigl[L(C)-L(C')\bigr]
=(u_\ell^C)^2-(u_\ell^{C'})^2.
\end{equation}

Greater uncertainty on dimension~$\ell$ favors whichever instruction set's guardrail relies less on it. When the choice is between larger misalignment and greater uncertainty, the following result limits how the ranking of two fixed instruction sets can change as a third dimension becomes more uncertain. Communicating the more uncertain dimension can become preferable and later become strictly worse, but it cannot then become preferable again as uncertainty on the third dimension rises.

\begin{proposition}[Uncertainty on an uncommunicated dimension]
\label{prop:otherdim}
Let $i$ and $j$ be distinct dimensions with $|b_i|>|b_j|$
and $v_i<v_j$. Fix an instruction set $C$ containing neither dimension
and a dimension $\ell\notin C\cup\{i,j\}$ with $b_\ell\ne0$.
Holding all primitives other than $v_\ell$ fixed, the set
\[
\left\{v_\ell>0:
L(C\cup\{j\})\le L(C\cup\{i\})\right\}
\]
is an interval, possibly empty or unbounded.
\end{proposition}

In the example with $x=3$, communicating dimension~2 is at least as good as communicating dimension~1 exactly for $t_0\le t\le5$. The upper endpoint is a reversal between these two instruction sets, not a further change in the optimal instruction: dimension~3 is already uniquely optimal for $t>4$.

\section{Harmful and safe communication}\label{sec:harm}

Without guardrails, no instruction raises the user's loss (Proposition~\ref{prop:benchmark}(i)). With an optimally designed guardrail, truthful communication aligns the AI's preferences with the user's, but need not improve her outcome. A correction can remove misalignment that helps the guardrail control other conflicts. We first characterize this harm, then identify instruction sets whose communication is uniformly safe, and show that instructions that do not backfire are complements. Finally, we ask whether the user can improve delegation by inducing useful misalignment through her instructions.

\subsection{When a correction hurts}\label{sec:whyhurt}

By the identity~\eqref{eq:Delta} for the benefit of an instruction, a correction helps only when the squared misalignment it removes exceeds the reduction in the value of guardrail design that it causes. We say that the instruction on $i$ \emph{backfires} relative to $C$ if $\Delta_i(C)<0$, and we use the term for sets of instructions in the same way as \emph{beneficial}.

Return to Example~\ref{ex:interval} with $t=4$ and $x>6$, to the right of the last dot in Figure~\ref{fig:interval}(b). Dimension~1 is the most misaligned, yet communicating it raises loss from $L_0(x)$ to $L_1=2$, even though the user redesigns the guardrail. Under silence, the guardrail relies on dimension~1, where restriction has the lowest information cost, to control all three conflicts. Correcting that misalignment leaves only conflicts on dimensions~2 and~3, for which full discretion is optimal. The instruction therefore removes the squared misalignment $x$ but gives up the entire value of guardrail design, $\lambda_0>x$. The loss of this inexpensive means of control outweighs the direct gain from correcting the misalignment.

The example turns on the low information cost of restricting dimension~1. More generally, hold the user's other instructions fixed and let $U$ index the dimensions that remain uncommunicated after communicating $i$. Write $R_U=R(b_U,V_U)$ for the loss after this correction, with $R_U=0$ if $U=\varnothing$. If $i$ is left uncommunicated instead, the user's loss on all uncommunicated dimensions approaches $v_i$ as the misalignment on $i$ grows, as explained after Proposition~\ref{prop:selection}. Comparing the two losses gives the following result.

\begin{proposition}[When a correction hurts]\label{prop:hurt}
Fix an instruction set $C$ and a dimension $i\notin C$. Let $U=\cN\setminus(C\cup\{i\})$ and $R_U=R(b_U,V_U)$, and hold $b_U$ and $V$ fixed.
\begin{enumerate}
\item[(i)] Communicating $i$ in addition to $C$ is weakly beneficial for every $b_i$ if and only if $v_i\ge R_U$.
\item[(ii)] If $v_i<R_U$, there is a cutoff $\bar x\ge0$ such that communicating $i$ backfires if and only if $b_i^2>\bar x$. Moreover, $\Delta_i(C)\to v_i-R_U$ as $|b_i|\to\infty$.
\end{enumerate}
\end{proposition}

The condition compares two losses. If large misalignment on $i$ is left in place, the user's loss on all uncommunicated dimensions is about $v_i$. If it is corrected, her loss is $R_U$. The correction hurts when the first is smaller, and once an instruction backfires it does so at every larger magnitude of its misalignment. In the example, $v_1=3/2<R_U=2$ and the cutoff is $\bar x=6$. Lemma~\ref{lem:criterion} in Appendix~\ref{app:comm} gives the exact test at each level of misalignment. If the user can also reallocate her remaining $k-1$ instructions, the comparison is with $v_i^*$ instead of $R_U$ (Proposition~\ref{prop:selection}(iii)); the threshold for $v_i$ is then lower, since $v_i^*\le R_U$ for every instruction set $C$ of size at most $k-1$ that excludes~$i$.

\subsection{Safe communication}\label{sec:safe}\label{sec:saferule}

The preceding comparisons hold some misalignment fixed. We now ask which instruction sets guarantee that communication will not raise loss at any misalignment vector. A set $C$ of dimensions is \emph{uniformly safe} if communicating it truthfully is weakly beneficial relative to silence at every misalignment vector, that is, if $L(C)\le L(\varnothing)$ for all $b\in\R^n$. The guarantee must therefore hold as the misalignment on both the communicated and uncommunicated dimensions varies.

\begin{theorem}[Uniformly safe communication]\label{thm:safe}
\leavevmode\par
\begin{enumerate}
\item[(i)] A nonempty instruction set $C$ is uniformly safe if and only if
\[
\min_{i\in C}v_i\ge\max_{j\notin C}v_j.
\]
In particular, communicating the $k$ most uncertain dimensions is uniformly safe for every budget.
\item[(ii)] From any instruction set that leaves some dimension uncommunicated, also communicating a most uncertain remaining dimension cannot raise loss. Consequently, an optimal instruction set of size exactly $k$ exists.
\end{enumerate}
\end{theorem}

To understand sufficiency, communicate the dimensions in $C$ one at a time, in decreasing order of uncertainty. Under the ranking in part~(i), each is a most uncertain remaining dimension when it is communicated. If any dimensions remain afterward, their loss $R_U$ is at most their greatest uncertainty (Lemma~\ref{cor:ball}), and therefore at most the uncertainty of the dimension being corrected; if none remain, the loss is zero. Proposition~\ref{prop:hurt}(i) then ensures that each correction weakly reduces loss, so the whole instruction set is uniformly safe.

Conversely, suppose a communicated dimension $i$ is less uncertain than an uncommunicated dimension $j$. Put sufficiently large, equal misalignment on $i$ and $j$, and none elsewhere. A joint guardrail facing this misalignment controls it at an information cost of $(v_i+v_j)/2$. After communicating $C$, only the conflict on $j$ remains, at a loss of $v_j$. Since $v_i<v_j$, this misalignment vector makes communication harmful.

The same reasoning allows any instruction set to be expanded safely. Already aligned dimensions drop out of the delegation problem, so adding a most uncertain remaining dimension cannot raise loss. Repeating this step fills the instruction budget without making the user worse off, which gives part~(ii). Communicating the most uncertain dimensions thus provides a guarantee against harm; a different instruction set can still be better at the actual misalignment, as in Example~\ref{ex:interval}.

\subsection{Complementarity}\label{sec:interactions}\label{sec:plan}

Without guardrails, the reductions in loss from different instructions add up (Proposition~\ref{prop:benchmark}(ii)). When the user can give several instructions, correcting one dimension changes the value of correcting another through the optimal guardrail. For an instruction set $C$ and distinct $i,j\notin C$, define the interaction as the increase in the benefit of $i$ after $j$ is communicated:
\[
\Gamma_{ij}(C):=\Delta_i(C\cup\{j\})-\Delta_i(C).
\]

The instructions are complements if $\Gamma_{ij}(C)>0$, substitutes if $\Gamma_{ij}(C)<0$, and additive if $\Gamma_{ij}(C)=0$. The squared misalignment removed by the two instructions is additive, so any interaction comes from how one correction changes the value of guardrail design lost to the other. Under imposed full discretion, or when full discretion is optimal before and after either or both instructions, the instructions are additive, as in Proposition~\ref{prop:benchmark}.

\begin{proposition}[Complementarity of beneficial instructions]\label{prop:helpful}
For an instruction set $C$ and distinct $i,j\notin C$ ordered so that $v_i\le v_j$, if $\Delta_i(C)\ge0$, then $\Gamma_{ij}(C)\ge0$. In particular, two instructions that are each weakly beneficial are weak complements.
\end{proposition}

Thus, if two instructions are each weakly beneficial at the same instruction set, that is, if neither backfires, giving either makes the other weakly more valuable. A guardrail controls the remaining conflicts together while discarding information in one direction. The squared misalignment that an instruction removes does not depend on the other instructions, so any interaction comes from the value of guardrail design. When the instructions are beneficial, giving one lowers the value of guardrail design and leaves less of it for the other to give up.

Instructions that backfire interact differently with other instructions. Proposition~\ref{prop:helpful} requires the instruction on the less uncertain dimension to be weakly beneficial; the other instruction need not be beneficial. Without that requirement, instructions can be substitutes. Table~\ref{tab:interaction-signs} in Online Appendix~\ref{app:interaction-details} gives examples of both signs, and Corollary~\ref{cor:interactionrank} gives sufficient conditions based on relative uncertainty.

\paragraph{Example~\ref{ex:interval} continued: two instructions.}
Return to $x=3$ and $t=4$. Communicating dimensions~1 and~2 leaves only dimension~3, with loss $\min\{b_3^2,v_3\}=1$. The benefit of communicating dimension~1 is therefore $L_2-1\approx0.91$ after dimension~2 has been communicated, compared with $L_0-L_1\approx0.24$ on its own. Correcting dimension~2 has already reduced the value of guardrail design from $2.76$ to $2.09$, so correcting dimension~1 now gives up less of that value.

Two beneficial instructions given together therefore reduce loss by at least the sum of their individual benefits at the same starting instruction set. The same inequality holds for any set of instructions that are each weakly beneficial at that instruction set: as each instruction is given, the remaining instructions stay weakly beneficial, so the pairwise result continues to apply. Evaluating such instructions separately can understate their joint value. An interface that lets users state more preferences should therefore be evaluated by what the additional instructions achieve together.

Without guardrails, the optimal instruction sets for successive budgets can be chosen to be nested: a larger budget adds instructions without replacing any (Proposition~\ref{prop:benchmark}(iii)). With complementary instructions, they need not be.

\begin{example}[Optimal instruction sets need not be nested]\label{ex:nonnest}
There are four dimensions with squared misalignment $(b_1^2,b_2^2,b_3^2,b_4^2)=(6,6,4,2)$ and uncertainty $v=(4,4,\tfrac12,10)$. The unique optimal instruction set of size one is $\{4\}$, with loss approximately $2.97$. The unique optimal instruction set of size two is $\{1,2\}$, with loss approximately $1.84$. The best instruction set of size two that contains dimension~4 costs approximately $2.29$.
\end{example}

In this example, one instruction is best spent on the most uncertain dimension. With two instructions, correcting dimensions~1 and~2 lets the guardrail rely mainly on the low-uncertainty dimension~3 to control the remaining conflict on dimension~4. Spending an instruction on dimension~4 instead leaves one of the larger conflicts on dimensions~1 and~2 to be controlled. A user who commits to the best first instruction therefore misses the best pair. Online Appendix~\ref{app:nonnest} gives the calculations.

\subsection{Strategic instructions}\label{sec:reports}

A truthful instruction can remove misalignment that helps the guardrail control other conflicts. If the user can choose what to say, she may instead induce such misalignment deliberately. We now allow her to choose the requested corrections $\widehat b_C$, while maintaining our assumption that the AI adopts her instructions literally. Her true preferences and the information environment are unchanged.

Fix an instruction set $C$ and write $U=\cN\setminus C$. After reordering, the residual misalignment is $d=(d_C,b_U)$, where $d_C=b_C-\widehat b_C$. Truthful instructions set $d_C=0$ and uniquely minimize the full-discretion loss $\norm{d_C}^2+\norm{b_U}^2$. With an adjustable guardrail, the infimum loss is
\[
\underline L(C)=\inf_{d_C\in\R^C}R((d_C,b_U),V).
\]

Truthful instructions are \emph{optimal} at $b_U$ if they attain this infimum. Let $R_U=R(b_U,V_U)$ be the loss from truthful instructions and let $m_C=\min_{i\in C}v_i$ be the least uncertainty on a communicated dimension.
\begin{proposition}[Strategic instructions and safe communication]\label{prop:truthsafe}
Fix a nonempty instruction set $C$.
\begin{enumerate}
\item[(i)] Truthful instructions are optimal for every $b_U$ if and only if $C$ is uniformly safe.
\item[(ii)] Fix $b_U$. If $R_U\le m_C$, truthful instructions are optimal. If $R_U>m_C$, the user improves on truthful instructions by inducing sufficiently large misalignment, of either sign, on a least uncertain communicated dimension while instructing truthfully on the others. As this misalignment grows, her loss converges to $m_C$, the infimum over all instructions.
\end{enumerate}
\end{proposition}

To see why part~(i) holds, fix $b_U$. The definition of $\underline L(C)$ gives
\begin{equation*}
R((0,b_U),V)-\underline L(C)
=\sup_{d_C\in\R^C}\bigl[R((0,b_U),V)-R((d_C,b_U),V)\bigr].
\end{equation*}
The left-hand side compares truthful loss with the infimum loss over all instructions, so it measures the gain from choosing instruction content. At the hypothetical misalignment vector $(d_C,b_U)$, truthful communication removes $d_C$ and yields $R((0,b_U),V)$, whereas silence yields $R((d_C,b_U),V)$. The difference on the right is therefore the harm from communication at that misalignment vector.

Since $d_C=0$ is feasible, both sides are nonnegative. They are zero exactly when truthful instructions are optimal, or equivalently, when communicating $C$ truthfully cannot raise loss at any misalignment vector $(d_C,b_U)$. Requiring this for every $b_U$ is precisely uniform safety. By Theorem~\ref{thm:safe}, this guarantee holds exactly when every communicated dimension is at least as uncertain as every uncommunicated one.

Part~(ii) describes how the user gains at a given $b_U$. Her infimum loss is
\begin{equation}\label{eq:reportblock}
\underline L(C)=\min\{R_U,m_C\}.
\end{equation}
The user compares the loss from correcting the communicated misalignment with the information cost of relying on the least uncertain communicated dimension. When $R_U>m_C$, no finite instruction attains the infimum $m_C$: her loss approaches it only as the induced misalignment grows without bound (Appendix~\ref{app:reports}). If the induced misalignment is bounded in norm, an optimal instruction is either truthful or uses the full bound on a least uncertain communicated dimension (Online Appendix~\ref{app:bounded-reports}).

To approach $m_C$, the user chooses $i^*\in\arg\min_{i\in C}v_i$, induces $d_{i^*}=\pm M$, and instructs truthfully on every other communicated dimension, so $d_j=0$ for $j\in C\setminus\{i^*\}$. As $M\to\infty$, the guardrail turns toward dimension~$i^*$. Its small weights on the uncommunicated dimensions, multiplied by the large induced misalignment, still offset their conflicts.  Either sign gives the same loss, since what matters is how far the AI's ideal action on dimension~$i^*$ is from the user's, not on which side. When $M>|b_{i^*}|>0$, one of the two instructions over-corrects the misalignment on that dimension, and the other corrects it in the wrong direction.

Return to Example~\ref{ex:interval} with $b=(\sqrt{3},1,1)^{\top}$, $t=4$, and $C=\{1\}$. Truthful communication lowers loss from approximately $2.24$ under silence to $R_U=2$. Yet $m_C=3/2$, so strategic instructions can do better. An instruction inducing misalignment of magnitude $M$ on dimension~1 gives loss below $2$ when $M^2>6$ and approaches $3/2$ as $M$ grows. Strategic instructions can therefore be valuable even when truthful communication is beneficial at the actual misalignment.

\section{Extensions and conclusions}\label{sec:extensions}

\subsection{Correlated information}\label{sec:correlation}

We now allow an arbitrary covariance matrix $V\succ0$. An optimal guardrail is still a single linear restriction whenever restriction is useful. Unlike in the uncorrelated model, however, the guardrail may also use dimensions on which the AI is already aligned. Communication still corrects the original dimensions, so whether it is uniformly safe depends on how those dimensions relate to the directions of uncertainty.

\begin{proposition}[Optimal delegation with correlated information]\label{prop:robustgeneral}\label{sec:generaldelegation}
Let $V\succ0$ and $d\in\R^n$, and define
\[
 \lambda(d,V)=\bigl[\lambda_{\max}(dd^{\top}-V)\bigr]_+
 =\max_{\norm u\le1}\bigl[(u^{\top}d)^2-u^{\top}Vu\bigr],
\]
where $[z]_+=\max\{z,0\}$. Then
\begin{equation}\label{eq:generalvalue}
 R(d,V)=\norm d^2-\lambda(d,V)
 =\min_{\norm u\le1}\bigl[\norm d^2-(u^{\top}d)^2+u^{\top}Vu\bigr].
\end{equation}
The value is attained by a guardrail, and no incentive-compatible stochastic mechanism improves on it. Specifically:
\begin{enumerate}
\item[(i)] Full discretion is optimal if and only if
\begin{equation*}
 d^{\top}V^{-1}d\le1.
\end{equation*}
Its loss is then $\norm d^2$.
\item[(ii)] Otherwise $\lambda>0$ is the unique positive solution of
\begin{equation*}
 d^{\top}(V+\lambda I)^{-1}d=1,
\end{equation*}
and an optimal guardrail is
\begin{equation*}
 D^*=\{a:u^{*\top}(a-b)\ge0\},\qquad
 u^*=\frac{(V+\lambda I)^{-1}d}{\norm{(V+\lambda I)^{-1}d}}.
\end{equation*}
\end{enumerate}
\end{proposition}

\paragraph{Rotation to uncorrelated directions.}\label{sec:rotation}
The guardrail balances misalignment against uncertainty along combinations of dimensions. To make this comparison, choose orthonormal eigenvectors $q_l$ of $V$ with eigenvalues $\mu_1\le\cdots\le\mu_n$, and let $Q=[q_1\ \cdots\ q_n]$. Write
\[
 V=Q\Lambda Q^{\top},\qquad
 \Lambda=\operatorname{diag}(\mu_1,\ldots,\mu_n),\qquad z=Q^{\top}d.
\]
The state has variance $\mu_l$ along direction $q_l$, so restricting actions in a direction with less uncertainty has a lower information cost. Rotating actions, states, and misalignment vectors by $Q^{\top}$ preserves both players' losses, maps $\cP(V)$ onto $\cP(\Lambda)$, and preserves incentive compatibility. Hence
\[
 R(d,V)=R(Q^{\top}d,\Lambda)=R(z,\Lambda),
\]
and Theorem~\ref{thm:robust} applies in the rotated coordinates.

When restriction is useful, the optimal direction has components proportional to $z_l/(\mu_l+\lambda)$ in these coordinates. As in the uncorrelated model, the guardrail discounts misalignment by the uncertainty in the direction it restricts. Full discretion is optimal within the ellipsoid $\{d:d^{\top}V^{-1}d\le1\}$.

\paragraph{Communicated dimensions and the guardrail.}\label{sec:oned}
Correlation can make an aligned action useful for controlling a misaligned one. To see why, consider a two-dimensional problem in which the AI is aligned on dimension~1, wants a higher action than the user on dimension~2, and the user's ideal actions on the two dimensions are positively correlated. When restriction is useful, the optimal guardrail is
\[
 a_2-b_2\le c\,(a_1-b_1),\qquad \text{where } c=\frac{V_{12}}{V_{11}+\lambda}>0.
\]
This guardrail allows both actions to rise together, accommodating the movements that the two ideal actions share while limiting how far the second action can rise relative to the first. The restricted direction is proportional to $(-c,1)$ and has less uncertainty than dimension~2 alone, so restricting it sacrifices less information.

More generally, for truthful instructions on $C$, let $U=\cN\setminus C$, write $V_{CU}$ for the covariance block between the two sets, and write $V_U=V_{UU}$. Using the aligned actions in $C$ can lower the information cost of controlling the remaining conflict, so
\[
 L(C)\le R(b_U,V_U).
\]
The user can attain the right-hand side by leaving the aligned actions unrestricted and designing a guardrail only for the uncommunicated dimensions.

\paragraph{Communication in the original dimensions.}
Rotation simplifies delegation, but it does not change which preferences the user can communicate. The user still corrects original dimensions rather than the directions $q_l$. Writing $\widetilde b=Q^{\top}b$, communicating dimension $i$ changes the rotated misalignment by
\begin{equation*}
 \widetilde b\longmapsto\widetilde b-b_iQ^{\top}e_i,
\end{equation*}
where $e_i$ is the $i$th unit vector. A single instruction can therefore change conflict along several uncorrelated directions, even though the total squared misalignment falls by $b_i^2$. Uniformly safe communication must account for these changes across directions.

\paragraph{Safe communication.}\label{sec:correlatedsafety}
Correlation can make every individual truthful instruction harmful. Appendix~\ref{app:all-messages-harmful} gives a two-dimensional example in which either correction raises loss even after the user redesigns the guardrail, so she optimally leaves an instruction budget of one unused. With uncorrelated information, by contrast, communicating a most uncertain remaining dimension can never raise loss (Theorem~\ref{thm:safe}). The next result characterizes which instruction sets are uniformly safe when information is correlated.

\begin{proposition}[Uniformly safe communication with correlated information]\label{prop:safegeneral}
Let $V\succ0$, let $C$ be a nonempty instruction set, and write $U=\cN\setminus C$. Communicating $C$ is uniformly safe if and only if
\[
 V_{CU}=0
 \qquad\text{and}\qquad
 \lambda_{\min}(V_C)\ge\lambda_{\max}(V_U),
\]
where $V_C$ and $V_U$ are the principal blocks of $V$ on the communicated and uncommunicated dimensions.
\end{proposition}

The uncertainty condition generalizes Theorem~\ref{thm:safe}(i): every unit direction within the communicated dimensions must have at least as much uncertainty as every unit direction within the uncommunicated ones. Correlation within either group changes the relevant directions, but the comparison still favors communicating preferences where restriction would sacrifice more information.

The requirement that the two groups be uncorrelated is automatic in the main model. With correlation between the groups, a guardrail can use communicated dimensions to control the remaining conflict. At a suitable misalignment vector, small misalignment on those dimensions in the direction of the guardrail's weights on them raises the value of guardrail design by more than its own squared cost. Removing it through communication then raises loss. Correlation between the groups therefore rules out uniform safety, although communication can still help at particular misalignment vectors.

Other connections between communication and delegation also survive correlation. Full-discretion loss depends only on residual misalignment, and a correction's gain still equals the squared misalignment removed plus the resulting change in the value of guardrail design (Proposition~\ref{prop:benchmark} and~\eqref{eq:Delta}). Truthful instructions are optimal at every misalignment vector exactly when the instruction set is uniformly safe (Proposition~\ref{prop:truthsafe}(i)), now under the conditions in Proposition~\ref{prop:safegeneral}.

\subsection{Known distributions}\label{sec:bayesian}

Our communication results are derived under the max--min criterion, and different instruction sets can have different worst-case distributions. A natural concern is that harmful communication is an artifact of this criterion. It is not: harmful communication can arise when the distribution is known. We illustrate this effect by scaling the misalignment while holding the state distribution fixed.

For a known distribution $F\in\cP(V)$, write $R_F(d)$ for the user's infimum expected loss over guardrails at residual misalignment $d$.

\begin{proposition}[Harmful communication with a known distribution]\label{prop:largebias}
Fix $V\succ0$ and a known distribution $F\in\cP(V)$. Every instruction set $C$ that is not uniformly safe under moment ambiguity admits a misalignment vector $b$ for which truthful communication strictly raises the user's optimal expected loss:
\[
 R_F(d^C)>R_F(b).
\]
\end{proposition}

The argument uses large misalignment to isolate the information cost of restriction by scaling the misalignment vector to $\alpha b$, with $\alpha>0$, while holding $F$ fixed. A guardrail along the remaining conflict becomes asymptotically optimal, and for $d^C\ne0$,
\[
 \lim_{\alpha\to\infty}R_F(\alpha d^C)
 =\frac{(d^C)^{\top}Vd^C}{\norm{d^C}^2}.
\]
The robust loss has the same limit. When an instruction set fails uniform safety, there is a misalignment vector at which communication raises this limiting loss. The positive limiting gap then implies harmful communication at sufficiently large scales of misalignment. For a known distribution, the limit follows from \citet[Proposition~8]{frankel2016}; Appendix~\ref{app:severe} gives the argument. The scale at which harm arises can depend on $F$.

With uncorrelated information, this limiting loss is the average uncertainty weighted by squared misalignment on the uncommunicated dimensions. In Example~\ref{ex:interval} with $t=4$, silence has limiting loss $(3x/2+8)/(x+2)$, while communicating dimension~1 has limiting loss $4$. The correction therefore raises loss for every $x>0$ once misalignment is sufficiently large, even when the user knows the distribution and redesigns the guardrail.

\subsection{Concluding remarks}\label{sec:conclusion}

We study AI alignment when a user can communicate only some of her preferences and can restrict the AI's actions with a guardrail. Communicating a preference removes a conflict, but it also changes how the guardrail controls the conflicts that remain. In the main model, this interaction drives three findings. First, greater uncertainty on a dimension favors communicating it, whereas larger misalignment need not: misalignment on a dimension with little uncertainty can be left to the guardrail at low information cost. Second, correcting misalignment can raise the user's loss, although communicating the most uncertain dimensions is uniformly safe. Third, instructions that are each worth giving reinforce one another. When the user can choose the content of her instructions, she may gain from inducing large misalignment on a communicated dimension, and truthful instructions are optimal at every misalignment on the uncommunicated dimensions exactly when her instruction set is uniformly safe.

These results rest on a characterization of robustly optimal delegation in several dimensions. When the user knows only the mean and covariance of the state, the optimal guardrail is a single linear restriction or none, in closed form up to a scalar. This tractability is what makes the joint design of communication and guardrails amenable to analysis. More broadly, the value of aligning an AI depends on the communication and control options available to its user.

\appendix
\numberwithin{theorem}{section}
\numberwithin{proposition}{section}
\numberwithin{lemma}{section}
\numberwithin{corollary}{section}
\numberwithin{example}{section}
\numberwithin{remark}{section}

\section{Robustly optimal delegation: proofs}\label{app:delegation}

Replacing each action $a$ by $b-a$ and the state $\theta$ by $-\theta$, with guardrails and menus of lotteries transformed accordingly, maps $\cP(V)$ onto itself and preserves both players' losses and incentive compatibility. Throughout the appendices, we work in these coordinates: the user's ideal action is $\theta$, the AI's ideal action is $\theta+d$, and the optimal halfspaces in Theorem~\ref{thm:robust} and Proposition~\ref{prop:robustgeneral} take the form $\{a:u^{*\top}a\le0\}$.

\subsection{Proof of the delegation results}\label{app:robust}

We prove Proposition~\ref{prop:robustgeneral} for $V\succ0$; Theorem~\ref{thm:robust} is its diagonal specialization. Write $p=\theta+d$ for the AI's ideal action. The proof constructs a guardrail with loss at most $\norm d^2-\lambda$ under every admissible distribution, then a distribution under which no incentive-compatible mechanism does better.

\paragraph{Incentive-compatible mechanisms.}
A stochastic mechanism without transfers offers a menu of action lotteries. At each ideal action $p$, the AI chooses a lottery minimizing its expected quadratic loss. This includes direct incentive-compatible mechanisms and deterministic delegation sets, and permits any measurable selection among optimal lotteries. Lotteries with infinite second moment can be discarded whenever a finite-cost option exists; a menu with no such option cannot improve the user's value.

Represent a lottery by its mean $m$ and total variance $\tau\ge0$. Define the convex indirect utility
\[
G(p)=\sup_{(m,\tau)\text{ in the menu}}\{2m^{\top}p-\norm m^2-\tau\}.
\]
Completing the square and using incentive compatibility gives
\begin{equation}\label{eq:Gbound}
G(p)\le\norm p^2,\qquad \zeta(p):=2m(p)\in\partial G(p).
\end{equation}
This is the convex-utility representation of \citet{kleiner2025}. Since the selected lottery satisfies $\norm{m(p)}^2+\tau(p)=2m(p)^{\top}p-G(p)$, the user's expected loss under $F\in\cP(V)$ is
\begin{equation}\label{eq:LFG}
L_F(G)=\operatorname{tr}V+\E_F[d^{\top}\zeta(p)-G(p)].
\end{equation}
The notation $L_F(G)$ leaves the selection of $\zeta$ implicit; wherever $G$ is differentiable, $\zeta=\nabla G$.

A fixed finite-cost lottery bounds $G$ below by an affine function, while \eqref{eq:Gbound} bounds it above quadratically. Convexity then gives $|G(p)|=O(1+\norm p^2)$ and $\norm{\zeta(p)}=O(1+\norm p)$: for the second bound, apply the subgradient inequality at $p+(1+\norm p)e$, where $e$ is the subgradient's unit direction. These bounds ensure integrability in \eqref{eq:LFG} and justify the integrations by parts below.

\paragraph{The candidate value and its upper bound.}
The variational characterization of the largest eigenvalue gives
\[
\lambda=\max_{\norm u\le1}\{(u^{\top}d)^2-u^{\top}Vu\}
=\max\{0,\lambda_{\max}(dd^{\top}-V)\}.
\]
Thus $\lambda=0$ exactly when $V-dd^{\top}\succeq0$, or equivalently $d^{\top}V^{-1}d\le1$. If $\lambda>0$, choose a maximizing unit vector $u^*$ oriented so that $\beta=u^{*\top}d>0$. The eigenvector equation yields
\begin{equation}\label{eq:betasigma}
\beta d=(V+\lambda I)u^*,\qquad
\beta^2-\nu=\lambda,\qquad \nu=u^{*\top}Vu^*.
\end{equation}
It follows that $d^{\top}(V+\lambda I)^{-1}d=1$ and $u^*$ is proportional to $(V+\lambda I)^{-1}d$. The left side of this scalar equation strictly decreases from $d^{\top}V^{-1}d$ to zero, proving existence and uniqueness of the positive root.

Full discretion gives loss $\norm d^2$. When $\lambda>0$, projection onto $D^*=\{a:u^{*\top}a\le0\}$ gives $a=p-(u^{*\top}p)_+u^*$. Write $G_{D^*}$ for this guardrail's indirect utility. With $X=u^{*\top}\theta$,
\[
\norm{a-\theta}^2=\norm d^2-\beta^2+
\begin{cases}
\beta^2,&X<-\beta,\\
X^2,&X\ge-\beta.
\end{cases}
\]
The final term is at most $X^2$, so
\begin{equation}\label{eq:upper}
L_F(G_{D^*})\le\norm d^2-\beta^2+\nu=\norm d^2-\lambda
\qquad(F\in\cP(V)).
\end{equation}
Equality holds whenever the halfspace binds almost surely.

\paragraph{A matching lower bound when $\lambda=0$.}
Take independent $\xi\sim\mathrm{Exp}(1)$ and $Z\sim N(0,V-dd^{\top})$, and set $\theta=d(\xi-1)+Z$. This law $F$ has mean zero and covariance $V$. It is absolutely continuous. If $d^{\top}V^{-1}d<1$, the Gaussian covariance is positive definite. At $d^{\top}V^{-1}d=1$, its range has codimension one and is orthogonal to $V^{-1}d$; the independent term $d\xi$ supplies the missing dimension. Therefore $\zeta(p)=\nabla G(p)$ almost surely.

Conditional on $Z$, integrate $G(dt+Z)$ against the exponential density. The growth bounds above give
\[
\E[d^{\top}\nabla G(d\xi+Z)-G(d\xi+Z)\mid Z]=-G(Z).
\]
Using \eqref{eq:LFG} and \eqref{eq:Gbound},
\[
L_F(G)=\operatorname{tr}V-\E G(Z)
\ge\operatorname{tr}V-\E\norm Z^2=\norm d^2.
\]
Thus full discretion is optimal, including the boundary and $d=0$.

\paragraph{A matching lower bound when $\lambda>0$.}
Define
\[
r=\frac{Vu^*}{\nu},\qquad
\kappa=\frac{\nu}{\beta},\qquad
\eta=\frac{\lambda}{\beta}.
\]
Equation~\eqref{eq:betasigma} gives $d=\kappa r+\eta u^*$, $u^{*\top}r=1$, and $\beta=\kappa+\eta$. Let $\xi$ be gamma with shape $\beta^2/\nu>1$ and scale $\kappa$, so that $\E\xi=\beta$ and $\Var(\xi)=\nu$. Independently take
\[
Z\sim N\!\left(0,V-\frac{Vu^*u^{*\top}V}{\nu}\right),
\qquad \theta=(\xi-\beta)r+Z.
\]
The covariance of $Z$ is positive semidefinite with range $(u^*)^{\perp}$, and the resulting law $F^*$ has mean zero and covariance $V$. Since $u^{*\top}r=1$, $F^*$ is absolutely continuous even though $Z$ is supported on a hyperplane. Moreover, $u^{*\top}p=\xi>0$, so $D^*$ binds almost surely.

The gamma density satisfies $\kappa f'(t)/f(t)=\eta/t-1$. Conditional on $Z$, integration by parts along $r$ therefore gives
\[
\E[\kappa r^{\top}\nabla G(p)-G(p)]
=-\eta\E\!\left[\frac{G(p)}{\xi}\right].
\]
The boundary term at zero vanishes and $\E[1/\xi]<\infty$ because the shape exceeds one; polynomial growth controls the other boundary and the expectations. Since $d=\kappa r+\eta u^*$, equation~\eqref{eq:LFG} becomes
\[
L_{F^*}(G)=\operatorname{tr}V+
\eta\E\!\left[u^{*\top}\nabla G(p)-\frac{G(p)}{\xi}\right].
\]
Let $P=I-u^*u^{*\top}$. Convexity, $Pp=p-\xi u^*$, and \eqref{eq:Gbound} imply
\[
u^{*\top}\nabla G(p)-\frac{G(p)}{\xi}
\ge-\frac{G(Pp)}{\xi}
\ge-\frac{\norm{Pp}^2}{\xi}.
\]
The halfspace attains both inequalities: on the support of $F^*$ its indirect utility is $G_{D^*}(p)=\norm{Pp}^2$, with $u^{*\top}\nabla G_{D^*}(p)=0$. Consequently,
\[
L_{F^*}(G)\ge L_{F^*}(G_{D^*})=\norm d^2-\lambda,
\]
where the equality follows from almost-sure binding in \eqref{eq:upper}. This lower bound holds for every incentive-compatible stochastic mechanism and every selection among optimal lotteries. Together with the upper bound, it proves the delegation results. \qed

\subsection{Calculus for uncorrelated information}\label{app:calculus}

Throughout, $V=\operatorname{diag}(v_1,\ldots,v_n)$ with $v_i>0$. Define
\[
g_d(t)=\sum_i\frac{d_i^2}{v_i+t},\qquad t\ge0.
\]
The value of guardrail design $\lambda$ is zero if $g_d(0)\le1$, and otherwise solves $g_d(\lambda)=1$. For the dimensions $U$ left uncommunicated, write
\[
g_U(t)=\sum_{j\in U}\frac{b_j^2}{v_j+t},\qquad
\lambda_U=\lambda(d^C,V),\qquad R_U=\norm{b_U}^2-\lambda_U,
\]
where $C=\cN\setminus U$. Thus $R_U=L(C)$ indexes residual dimensions rather than instructions.

\begin{proof}[Proof of Corollary~\ref{cor:unbiased}]
Dimensions with zero residual misalignment contribute nothing to $g_d$ or $\norm d^2$, proving the reductions of $\lambda$ and $R$. Their coefficients in the optimal halfspace also vanish. Projection onto that halfspace therefore leaves these coordinates at $p_i=\theta_i$, as does full discretion.
\end{proof}

\begin{lemma}[The loss as an average of uncertainty]\label{cor:ball}
If $\lambda>0$, then
\[
R(d,V)=\sum_i\frac{d_i^2}{v_i+\lambda}v_i,
\qquad \sum_i\frac{d_i^2}{v_i+\lambda}=1.
\]
Loss therefore lies between the smallest and largest uncertainty levels on dimensions with nonzero misalignment. The upper bound also holds under full discretion when $d\ne0$, and $R(0,V)=0$. For the optimal unit direction $u^*$ when $\lambda>0$, the quantities $\beta=u^{*\top}d$ and $\nu=u^{*\top}Vu^*$ satisfy $\beta^2=\lambda+\nu$.
\end{lemma}

\begin{proof}
The root equation gives $\sum_i d_i^2v_i/(v_i+\lambda)=\norm d^2-\lambda$. Under full discretion, $\norm d^2\le(\max_{i:d_i\ne0}v_i)g_d(0)\le\max_{i:d_i\ne0}v_i$. The final identity follows from the eigenvector equation~\eqref{eq:betasigma}.
\end{proof}

\begin{lemma}[Comparative statics]\label{prop:statics}
For fixed $d$, loss is concave and nondecreasing in the uncertainty vector $v$. In the active region,
\[
\frac{\partial R}{\partial d_i}=2(d_i-\beta u_i^*),\qquad
\frac{\partial R}{\partial v_i}=(u_i^*)^2,\qquad
\frac{\partial\lambda}{\partial v_i}=-(u_i^*)^2,
\]
and, holding the sign of $d_i$ fixed,
\[
\frac{\partial R}{\partial(d_i^2)}=\frac{v_i-\nu}{v_i+\lambda}.
\]
At $d_i=0$, the last expression is the right derivative within the active region. Strictly inside the full-discretion region, $R=\norm d^2$. The value is continuous but need not be differentiable at the regime boundary.
\end{lemma}

\begin{proof}
The variational formula~\eqref{eq:R} is a minimum of affine functions of $v$ that are nondecreasing in every coordinate. For the derivatives, let $A=\sum_i d_i^2/(v_i+\lambda)^2$. The optimal direction satisfies $u_i^*=d_i/[(v_i+\lambda)\sqrt A]$, so $\beta=1/\sqrt A$ and $1/A=\lambda+\nu$. Implicit differentiation of $g_d(\lambda)=1$ gives
\[
\frac{\partial\lambda}{\partial(d_i^2)}=
\frac{1}{(v_i+\lambda)A},\qquad
\frac{\partial\lambda}{\partial v_i}=-(u_i^*)^2.
\]
The stated formulas follow from $R=\norm d^2-\lambda$, including the right derivative at $d_i=0$.
\end{proof}

\paragraph{Relative guardrail weights.}
For distinct $i,j$ with $d_i,d_j\ne0$, the ratio $|u_i^*|/|u_j^*|$ is proportional to $(v_j+\lambda)/(v_i+\lambda)$. Lemma~\ref{prop:statics} gives derivatives $-(u_i^*)^2<0$ for $v_j+\lambda$ and $1-(u_i^*)^2>0$ for $v_i+\lambda$ as $v_i$ rises. Thus the ratio strictly decreases throughout the active region.

\section{Which preferences to communicate: proofs}\label{app:comm}

Throughout this appendix, $V$ is diagonal. We use the residual-set notation $g_U$, $\lambda_U$, and $R_U=L(\cN\setminus U)$ from Appendix~\ref{app:calculus}.

\subsection{The benchmark and a test for beneficial communication}

\begin{proof}[Proof of Proposition~\ref{prop:benchmark}]
Under full discretion, $a-\theta=d^C$ in every state. The loss is therefore the sum of the squared misalignment on uncorrected dimensions, and communicating a dimension removes exactly its squared misalignment. Parts~(i) and~(ii) and the first claim in part~(iii) follow at once. Removing the $k$ largest terms minimizes the loss, which gives the second claim in part~(iii).
\end{proof}

For a residual set $U$ and $x>0$, define
\[
K_U(x)=\frac{x}{1-g_U(\lambda_U+x)}-\lambda_U-x.
\]
The denominator is positive: $g_U(\lambda_U)\le1$, and $g_U$ strictly decreases unless the residual misalignment vanishes, in which case $g_U=0$.

\begin{lemma}[When an instruction is beneficial]\label{lem:criterion}
For $i\notin U$ and $b_i^2>0$,
\[
\operatorname{sgn}(R_{U\cup\{i\}}-R_U)
=\operatorname{sgn}\bigl(v_i-K_U(b_i^2)\bigr).
\]
The function $K_U$ is nondecreasing, satisfies $0\le K_U(x)\le R_U$, and converges to $R_U$ as $x\to\infty$. If $\lambda_U>0$, then $K_U(0^+)=u_U^{*\top}V_Uu_U^*$, where $u_U^*$ is the optimal unit guardrail direction for the residual problem on $U$.
\end{lemma}

\begin{proof}
Put $x=b_i^2$ and $t=\lambda_U+x>0$. The benefit of the instruction is $t-\lambda_{U\cup\{i\}}$. Because the secular function decreases, this difference has the sign of
\[
1-g_U(t)-\frac{x}{v_i+t}
=\frac{x}{K_U(x)+t}-\frac{x}{v_i+t}.
\]
Both denominators are positive, so this proves the sign comparison, including the case $\lambda_{U\cup\{i\}}=0$.

For monotonicity, write $p_j=v_j+\lambda_U$ and $\gamma(x)=\sum_{j\in U}b_j^2/(p_j+x)$. Then
\[
\begin{aligned}
K_U(x)&=\frac{x\gamma(x)}{1-\gamma(x)}-\lambda_U,\\
K_U'(x)&=\frac{\displaystyle\sum_{j\in U}\frac{b_j^2p_j}{(p_j+x)^2}-\gamma(x)^2}{(1-\gamma(x))^2}\ge0.
\end{aligned}
\]
The inequality follows from Cauchy--Schwarz and $\sum_jb_j^2/p_j=g_U(\lambda_U)\le1$. Since $x\gamma(x)\to\norm{b_U}^2$, the limit is $R_U$, giving the upper bound. Nonnegativity is immediate when $\lambda_U=0$. Otherwise $g_U(\lambda_U)=1$, and
\[
1-\gamma(x)=x\sum_{j\in U}\frac{b_j^2}{p_j^2}+O(x^2).
\]
Thus $K_U(0^+)=1/\sum_jb_j^2/p_j^2-\lambda_U=u_U^{*\top}V_Uu_U^*\ge0$, by the optimal-direction formula. Monotonicity gives the lower bound for every $x>0$.
\end{proof}

\begin{lemma}[A guardrail can stand in for an instruction]\label{lem:bound}
For a residual set $U$ and $i\notin U$,
\[
R_{U\cup\{i\}}\le R_U+\min\{b_i^2,v_i\}.
\]
\end{lemma}

\begin{proof}
The benefit of the instruction on $i$ is $R_{U\cup\{i\}}-R_U=b_i^2-(\lambda_{U\cup\{i\}}-\lambda_U)$, and $\lambda_{U\cup\{i\}}\ge\lambda_U$ because $g_{U\cup\{i\}}\ge g_U$. This gives the bound $b_i^2$.

For the bound $v_i$, let $D_U\subseteq\R^U$ be an optimal guardrail for the residual problem on $U$, that is, $\R^U$ or the optimal halfspace, and consider the guardrail
\[
D=\{a\in\R^n:\ a_i=0,\ a_U\in D_U\},
\]
which leaves the communicated dimensions unrestricted. The AI's loss is a sum over coordinates. Facing $D$ with residual misalignment $b_i$ on dimension~$i$, $b_U$ on $U$, and zero elsewhere, it therefore chooses $a_j=\theta_j$ on each communicated dimension, $a_i=0$, and on $U$ the action it would choose facing $D_U$ with residual misalignment $b_U$. The user's loss is $\theta_i^2$ plus her loss on $U$. Under every $F\in\cP(V)$, the first term has mean $v_i$, and the second has mean at most $R_U$ because the marginal of $F$ on $U$ has mean zero and covariance $V_U$. Hence $R_{U\cup\{i\}}\le v_i+R_U$.
\end{proof}

\begin{lemma}[A most uncertain dimension]\label{lem:mostuncertain}
Let $U$ be a residual set and $i\notin U$. If $v_i\ge v_j$ for every $j\in U$, then $R_{U\cup\{i\}}\ge R_U$ for every $b_i$.
\end{lemma}

\begin{proof}
If $b_i=0$, the two losses coincide by Corollary~\ref{cor:unbiased}. If $b_U=0$, then $R_U=0$. Otherwise Lemma~\ref{cor:ball} bounds $R_U$ by the largest uncertainty on $U$, so $R_U\le v_i$, and Lemma~\ref{lem:criterion} gives $K_U(b_i^2)\le R_U\le v_i$. Hence $R_{U\cup\{i\}}\ge R_U$.
\end{proof}

\subsection{Communication priorities}

\begin{proof}[Proof of Proposition~\ref{prop:selection}]
Let $J^{\mathrm{in}}$ and $J^{\mathrm{out}}$ be the minimum losses over feasible instruction sets that contain $i$ and those that do not, respectively. Corollary~\ref{cor:unbiased} makes $J^{\mathrm{in}}$ independent of $v_i$ and $b_i$. Some optimal instruction set contains $i$ exactly when $J^{\mathrm{in}}\le J^{\mathrm{out}}$.

\emph{Part (i).} For every instruction set excluding $i$, the variational objective in~\eqref{eq:R} is nondecreasing in $v_i$. So is its minimum, and hence the minimum $J^{\mathrm{out}}$ over such instruction sets. The inequality $J^{\mathrm{in}}\le J^{\mathrm{out}}$ therefore persists as $v_i$ rises.

\emph{Part (ii).} Fix an instruction set excluding $i$, let $A$ be its other residual dimensions, and vary $x=b_i^2$. If $b_A=0$, its loss is $\min\{x,v_i\}$. Otherwise, full discretion gives the increasing loss $x+\norm{b_A}^2$. On the active branch, the secular root $\lambda(x)$ strictly increases, and the root equation gives
\begin{equation}\label{eq:Rx}
R(d^{\cN\setminus A}+\sqrt{x}\,e_i,V)
=v_i+\sum_{j\in A}\frac{b_j^2(v_j-v_i)}{v_j+\lambda(x)}.
\end{equation}
Here $d^{\cN\setminus A}$ is the full residual vector with zeros outside $A$; signs do not affect loss. The derivative of the right side with respect to $\lambda$ is $Q_A(\lambda)(v_i-\bar v_A(\lambda))$, where
\[
Q_A(\lambda)=\sum_{j\in A}\frac{b_j^2}{(v_j+\lambda)^2},\qquad
\bar v_A(\lambda)=\frac{\sum_{j\in A}b_j^2v_j/(v_j+\lambda)^2}{Q_A(\lambda)}.
\]
Under weights $p_j\propto b_j^2/(v_j+\lambda)^2$,
\[
\bar v_A'(\lambda)=-2\operatorname{Cov}_p\!\left(v,\frac1{v+\lambda}\right)\ge0.
\]
Thus the derivative can change sign only from positive to negative. Joining the active branch continuously to the increasing full-discretion branch shows that the loss of each fixed instruction set is weakly single-peaked in $x$.

Its upper contour sets are therefore intervals. Since $J^{\mathrm{out}}$ is the minimum of the losses of finitely many fixed instruction sets,
\[
\{x\ge0:J^{\mathrm{out}}(x)\ge J^{\mathrm{in}}\}
=\bigcap_{C:\ i\notin C,\ |C|\le k}
\{x\ge0:R(d^C,V)\ge J^{\mathrm{in}}\}
\]
is also an interval, including endpoint ties.

\emph{Part (iii).} Corollary~\ref{cor:unbiased} gives $J^{\mathrm{in}}=v_i^*$. For every instruction set excluding $i$, its secular root tends to infinity with $x$, so~\eqref{eq:Rx} gives loss converging to $v_i$. The same limit holds when $b_A=0$. There are finitely many instruction sets, hence $J^{\mathrm{out}}(x)\to v_i$. Comparing this limit with $v_i^*$ gives the two asserted cases.
\end{proof}

\begin{proof}[Proof of Proposition~\ref{prop:exchange}]
Let $C$ be an optimal instruction set that contains $j$ but not $i$, write $U=\cN\setminus C$ and $A=U\setminus\{i\}$, and put $x_i=b_i^2\ge x_j=b_j^2>0$. Omitting the instruction on $j$ is feasible, so $R_{U\cup\{j\}}\ge R_U$. Lemma~\ref{lem:criterion} therefore gives $v_j\ge K_U(x_j)$.

For $z\ge0$, let $F_i(z)=R(d^{\cN\setminus A}+\sqrt z\,e_i,V)$. We first show that $F_i$ is nondecreasing on $[0,x_i]$. If $\lambda_U=0$, full discretion is optimal throughout that interval and $F_i(z)=\norm{b_A}^2+z$. If $\lambda_U>0$, Lemmas~\ref{lem:criterion} and~\ref{prop:statics} give
\[
\begin{aligned}
\nu_U:=u_U^{*\top}V_Uu_U^*&=K_U(0^+)\le K_U(x_j)\le v_j\le v_i,\\
F_i'(x_i)&=\frac{v_i-\nu_U}{v_i+\lambda_U}\ge0.
\end{aligned}
\]
The calculation for fixed instruction sets in the preceding proof shows that the active derivative has the sign of $v_i-\bar v_A(\lambda(z))$, with $\bar v_A$ nondecreasing. It is therefore nonnegative at every smaller $z$ as well. The full-discretion branch is increasing; if $b_A=0$, the formula $F_i(z)=\min\{z,v_i\}$ gives the same conclusion. If $v_i>v_j$ and $\lambda_U>0$, the displayed derivative is strictly positive, so these comparisons are strict throughout $[0,x_i]$.

Define $F_j(z)=R(d^{\cN\setminus A}+\sqrt z\,e_j,V)$. After aligned coordinates are dropped, $F_i(x_j)$ and $F_j(x_j)$ differ only in the uncertainty $v_i\ge v_j$ of the added coordinate. Monotonicity in uncertainty yields
\[
R(d^{(C\setminus\{j\})\cup\{i\}},V)
=F_j(x_j)\le F_i(x_j)\le F_i(x_i)=R(d^C,V).
\]
The exchanged instruction set is therefore optimal. If also $x_i>x_j$ and $v_i>v_j$, the second inequality is strict, contradicting optimality of $C$.
\end{proof}

\begin{proof}[Proof of Corollary~\ref{cor:equal}]
For part~(i), Lemma~\ref{lem:mostuncertain} supplies an optimal instruction set of size $k$: starting from any optimal instruction set, communicating a most uncertain remaining dimension does not raise the loss, and repeating this step fills the budget. With equal nonzero misalignment, Proposition~\ref{prop:exchange} allows any communicated dimension to be replaced by an uncommunicated dimension with weakly greater uncertainty. Repeated exchanges reach any chosen set of the $k$ most uncertain dimensions.

For part~(ii), Theorem~\ref{thm:robust} gives $R(d,vI)=\min\{\norm{d}^2,v\}$. Communicating the $k$ most misaligned dimensions minimizes the residual squared norm and hence the loss.
\end{proof}

\begin{proof}[Proof of Proposition~\ref{prop:otherdim}]
Write $C_i=C\cup\{i\}$ and $C_j=C\cup\{j\}$, $U_i=\cN\setminus C_i$ and $U_j=\cN\setminus C_j$, and let $\lambda_i=\lambda(b_{U_i},V_{U_i})$ and $\lambda_j=\lambda(b_{U_j},V_{U_j})$ be the values of guardrail design after the two instruction sets.
By~\eqref{eq:agenda-loss}, $L(C_i)=R(b_{U_i},V_{U_i})$ and $L(C_j)=R(b_{U_j},V_{U_j})$. In this proof, $\alpha$, $\beta$, $\nu$, and $K$ are defined below; they are not the $\beta$ and $\nu$ of Lemma~\ref{cor:ball} or the $K_U$ of Lemma~\ref{lem:criterion}.

\emph{Ordering the two values of guardrail design.} For every $s\ge0$,
\[
g_{U_j}(s)-g_{U_i}(s)=\frac{b_i^2}{v_i+s}-\frac{b_j^2}{v_j+s}>0,
\]
because $b_i^2>b_j^2$ and $v_i<v_j$. Since the secular functions decrease, Theorem~\ref{thm:robust} gives $\lambda_j\ge\lambda_i$. If $\lambda_i>0$, then $g_{U_j}(\lambda_i)>g_{U_i}(\lambda_i)=1$, so $\lambda_j>\lambda_i$. The term $b_\ell^2/(v_\ell+s)$ of $g_{U_i}$ strictly decreases in $v_\ell$, so $\lambda_i$ is nonincreasing in $v_\ell$ and strictly decreasing where it is positive. The set of $v_\ell$ at which $\lambda_i>0$ is therefore an interval $(0,\bar t)$, with $0<\bar t\le\infty$.

For $v_\ell\ge\bar t$, $\lambda_i=0$, so $L(C_i)=\norm{b_{U_i}}^2$ does not depend on $v_\ell$, whereas $L(C_j)$ is nondecreasing in $v_\ell$ by Lemma~\ref{prop:statics}.

\emph{The interval property.} Write $t=v_\ell$ and $\delta=b_i^2-b_j^2>0$. Since $\norm{b_{U_i}}^2-\norm{b_{U_j}}^2=-\delta$,
\[
\Phi(t)=L(C_i)-L(C_j)=\lambda_j-\lambda_i-\delta,
\]
which is continuous in $t$; the proposition states that $\{t>0:\Phi(t)\ge0\}$ is an interval. The preceding comparison makes $\Phi$ nonincreasing on $[\bar t,\infty)$. On $(0,\bar t)$, both values of guardrail design are positive, $\gamma=\lambda_j-\lambda_i>0$, and both values are smooth in $t$, because each secular function has a negative derivative at its root. We show that, for $t\in(0,\bar t)$,
\begin{equation}\label{eq:otherdim-curvature}
\Phi(t)\le0\ \text{ and }\ \Phi'(t)=0\quad\Longrightarrow\quad \Phi''(t)<0.
\end{equation}

\emph{Derivatives of a value of guardrail design.} Fix $S\in\{U_i,U_j\}$ with value of guardrail design $\lambda>0$ at $t$, and write $z=t+\lambda$,
\[
Q=\sum_{m\in S}\frac{b_m^2}{(v_m+\lambda)^2},\qquad
\mu=\frac1Q\sum_{m\in S}\frac{b_m^2}{(v_m+\lambda)^3},\qquad
w=\frac{b_\ell^2}{z^2Q}.
\]
By the optimal halfspace formula in Theorem~\ref{thm:robust}, $w$ is the squared weight $(u_\ell^*)^2$ of the optimal guardrail on dimension~$\ell$. Differentiating $g_S(\lambda)=1$ in $t$ gives $\lambda'=-w$, as in~\eqref{eq:agenda-expertise-comparison}. Differentiating $Q$ then gives $Q'=2wQ(\mu-1/z)$, and differentiating $w=b_\ell^2/(z^2Q)$, with $z'=1-w$, gives
\begin{equation}\label{eq:otherdim-second}
\lambda''=2w\left(\frac{1-2w}{z}+w\mu\right).
\end{equation}
Attach the subscripts $i$ and $j$ to these objects for the residuals $U_i$ and $U_j$, and set $z=t+\lambda_i$, so that $t+\lambda_j=z+\gamma$.

\emph{Moments after the instruction.} For $s\ge0$ and $e=1,\dots,4$, let
\[
M_e(s)=\sum_{m\in U_i}\frac{b_m^2}{(v_m+\lambda_i+s)^e}.
\]
Then $M_1(0)=1$, $Q_i=M_2(0)$, and $\mu_i=M_3(0)/M_2(0)$. Since $U_j$ replaces dimension~$j$ in $U_i$ with dimension~$i$, its moments at $\lambda_j=\lambda_i+\gamma$ are
\[
\sum_{m\in U_j}\frac{b_m^2}{(v_m+\lambda_j)^e}=M_e(\gamma)+G_e,\qquad
G_e=b_i^2\alpha^e-b_j^2\beta^e,\qquad
\alpha=\frac1{v_i+\lambda_j}>\beta=\frac1{v_j+\lambda_j}.
\]
Each $G_e$ is positive, and $G_0=\delta$. In particular, $1=M_1(\gamma)+G_1$, $Q_j=M_2(\gamma)+G_2$, and $\mu_j$ is a weighted average of $M_3(\gamma)/M_2(\gamma)$ and $G_3/G_2$. We show that if $\gamma\le\delta$, both ratios are at most $\mu_i/(1+\gamma\mu_i)$, so that
\begin{equation}\label{eq:otherdim-moments}
\gamma\le\delta\quad\Longrightarrow\quad
\mu_i-\mu_j\ge\frac{\gamma\mu_i^2}{1+\gamma\mu_i}.
\end{equation}
For the first ratio, $\nu(s)=M_3(s)/M_2(s)$ satisfies $\nu'=-3M_4/M_2+2\nu^2\le-\nu^2$, because $M_4M_2\ge M_3^2$ by the Cauchy--Schwarz inequality. Hence $(1/\nu)'\ge1$, and $\nu(\gamma)\le\mu_i/(1+\gamma\mu_i)$. For the second ratio, $G_e^2-G_{e-1}G_{e+1}=b_i^2b_j^2(\alpha\beta)^{e-1}(\alpha-\beta)^2\ge0$ for $e=1,2$, so $G_3/G_2\le G_2/G_1\le G_1/\delta$. Subtracting the two root equations gives $G_1=M_1(0)-M_1(\gamma)=\gamma K$, where
\[
K=\sum_{m\in U_i}\frac{b_m^2}{(v_m+\lambda_i)(v_m+\lambda_i+\gamma)}.
\]
Put $f_m=1/(v_m+\lambda_i)$, and let $\pi_m=b_m^2f_m$, which are probability weights on $U_i$ because $M_1(0)=1$. Then $K=\E_\pi[f/(1+\gamma f)]$, $Q_i=\E_\pi[f]$, and $\mu_i=\E_\pi[f^2]/\E_\pi[f]\ge Q_i$. Jensen's inequality for the concave function $f\mapsto f/(1+\gamma f)$ gives $K\le Q_i/(1+\gamma Q_i)\le\mu_i/(1+\gamma\mu_i)$. Therefore, if $\gamma\le\delta$, then $G_3/G_2\le\gamma K/\delta\le K\le\mu_i/(1+\gamma\mu_i)$, which proves~\eqref{eq:otherdim-moments}.

\emph{Curvature at a stationary point.} Let $t\in(0,\bar t)$ satisfy $\Phi(t)\le0$ and $\Phi'(t)=0$. Since $\Phi'=\lambda_j'-\lambda_i'=w_i-w_j$, the two weights have a common value $w$, with $0<w<1$ because $U_j$ also carries the positive term $b_i^2\alpha^2$. Equal weights give $Q_j/Q_i=z^2/(z+\gamma)^2$. Under the probability weights $\rho_m=b_m^2f_m^2/Q_i$ on $U_i$, $\E_\rho[f]=\mu_i$, and convexity of $f\mapsto(1+\gamma f)^{-2}$ gives $M_2(\gamma)/Q_i=\E_\rho[(1+\gamma f)^{-2}]\ge(1+\gamma\mu_i)^{-2}$. Since $G_2>0$,
\[
\frac{z^2}{(z+\gamma)^2}=\frac{Q_j}{Q_i}>\frac{M_2(\gamma)}{Q_i}\ge\frac1{(1+\gamma\mu_i)^2},
\]
so $\mu_i>1/z$. As $\Phi(t)\le0$ means $\gamma\le\delta$, \eqref{eq:otherdim-moments} and the monotonicity of $u\mapsto u^2/(1+\gamma u)$ give $\mu_i-\mu_j>H$, where $H=\gamma/[z(z+\gamma)]$. Subtracting~\eqref{eq:otherdim-second} for the two residuals,
\[
\Phi''=-2w\bigl[(1-2w)H+w(\mu_i-\mu_j)\bigr]<-2w(1-w)H<0,
\]
which proves~\eqref{eq:otherdim-curvature}.

\emph{Completion.} Suppose that $\{t>0:\Phi(t)\ge0\}$ is not an interval, so that $\Phi(t_1)\ge0>\Phi(t_2)$ and $\Phi(t_3)\ge0$ for some $t_1<t_2<t_3$. Since $\Phi$ is nonincreasing on $[\bar t,\infty)$, $t_2<\bar t$, and replacing $t_3$ by $\bar t$ if $t_3>\bar t$ preserves $\Phi(t_3)\ge0$. Then $\Phi$ attains a negative minimum on $[t_1,t_3]$ at an interior point of $(0,\bar t)$, where $\Phi'=0$ and $\Phi''\ge0$, contradicting~\eqref{eq:otherdim-curvature}.
\end{proof}

\section{Harmful and safe communication: proofs}\label{app:harm}

Throughout this appendix, $V=\operatorname{diag}(v_1,\ldots,v_n)\succ0$.

\subsection{When a correction hurts}

\begin{proof}[Proof of Proposition~\ref{prop:hurt}]
In the notation of Appendix~\ref{app:calculus}, $\Delta_i(C)=R_{U\cup\{i\}}-R_U$. For $b_i\ne0$, Lemma~\ref{lem:criterion} gives
\[
\operatorname{sgn}\Delta_i(C)=\operatorname{sgn}\bigl(v_i-K_U(b_i^2)\bigr),
\]
where $K_U$ is nondecreasing, satisfies $K_U\le R_U$, and converges to $R_U$; it is continuous by its definition. If $v_i\ge R_U$, then $v_i\ge K_U(b_i^2)$, and the instruction is weakly beneficial for every $b_i$. If $v_i<R_U$, the set $\{x>0:K_U(x)>v_i\}$ is nonempty, open, and closed upward, so it equals $(\bar x,\infty)$ for some $\bar x\ge0$, and the instruction backfires exactly when $b_i^2>\bar x$. This proves part~(i) and the first claim in part~(ii).

For the limit, the proof of Proposition~\ref{prop:selection}(iii) shows that the loss of a fixed instruction set that excludes $i$ converges to $v_i$ as $b_i^2\to\infty$. Hence $R_{U\cup\{i\}}\to v_i$ and $\Delta_i(C)\to v_i-R_U$.
\end{proof}

\subsection{Uniform safety}

\begin{proof}[Proof of Theorem~\ref{thm:safe}]
Suppose every dimension in $C$ is at least as uncertain as every dimension outside it. Communicate the dimensions in $C$ in decreasing order of uncertainty. At each step, the dimension being corrected is at least as uncertain as every dimension left afterward, so Lemma~\ref{lem:mostuncertain} makes the correction weakly beneficial. This proves sufficiency in part~(i).

Conversely, if $i\in C$ and $j\notin C$ satisfy $v_i<v_j$, choose $b=s(e_i+e_j)$ with $s^2>v_j$. Communicating $C$ leaves only dimension~$j$ misaligned, at loss $v_j$. Before communication, the direction $(e_i+e_j)/\sqrt2$ gives loss at most $(v_i+v_j)/2<v_j$. Thus $C$ is not uniformly safe.

For part~(ii), aligned dimensions drop out by Corollary~\ref{cor:unbiased}. Applying Lemma~\ref{lem:mostuncertain} to a most uncertain remaining dimension weakly lowers loss. Repeating this step from an optimal instruction set fills the budget without changing its optimality.
\end{proof}

\subsection{Complementarity of beneficial instructions}

\begin{proof}[Proof of Proposition~\ref{prop:helpful}]

Let $A=\cN\setminus(C\cup\{i,j\})$ and order the pair so that $v_i\le v_j$. If either squared misalignment is zero, the interaction is zero. Otherwise fix $b_i^2=x>0$ and vary $b_j^2=y$ from zero to its original value $y_0>0$. Put $B=A\cup\{j\}$ and let $F(y)=R_{B\cup\{i\}}-R_B$ be the benefit of communicating $i$. We show $F(0)\ge F(y_0)$ whenever $F(y_0)\ge0$; their difference is $\Gamma_{ij}(C)$.

On any interval where $t=\lambda_B>0$, set $a=\lambda_{B\cup\{i\}}-t>0$, $q_{\ell}=v_{\ell}+t$, $r_{\ell}=b_{\ell}^2/q_{\ell}$ for $\ell\in B$, and
\[
\chi=\sum_{\ell\in B}\frac{r_{\ell}}{q_{\ell}+a},\qquad
H_0=\sum_{\ell\in B}\frac{r_{\ell}}{q_{\ell}},\qquad A_i=v_i+t+a.
\]
The $r_{\ell}$ sum to one. Subtracting the root equations gives $x=aA_i\chi$, so $F(y)=x-a\ge0$ implies $A_i\chi\ge1$. The denominator for differentiating the full root is
\[
H_1=\sum_{\ell\in B}\frac{b_{\ell}^2}{(q_{\ell}+a)^2}+\frac{x}{A_i^2}
=\chi-a\sum_{\ell\in B}\frac{r_{\ell}}{(q_{\ell}+a)^2}+\frac{a\chi}{A_i}
\le \chi.
\]
The inequality uses $\chi/A_i\le \chi^2\le\sum_{\ell} r_{\ell}/(q_{\ell}+a)^2$. Since $v_j\ge v_i$, we have $q_j\ge1/\chi-a$. Jensen's inequality for the concave function $z\mapsto z/(1+az)$ gives $\chi\le H_0/(1+aH_0)$. Therefore
\[
H_1\le \chi\le H_0(1-a\chi)
\le H_0\frac{q_j}{q_j+a}.
\]
Implicit differentiation yields
\[
\frac{d\lambda_{B\cup\{i\}}}{dy}
=\frac{1}{(q_j+a)H_1}
\ge\frac{1}{q_jH_0}=\frac{d\lambda_B}{dy}.
\]
Hence $F'(y)\le0$ wherever $F(y)\ge0$. If $\lambda_B=0$ on an open interval, the same conclusion follows because its derivative is zero and the other root is nondecreasing. Each root has at most one regime boundary as $y$ increases; continuity joins these intervals.

To cover weak benefit, a zero of $F$ cannot be approached from negative values as $y$ increases. At a zero with an active background, the derivative comparison is strict unless the uncertainty levels on all positive-weight background dimensions, $v_i$, and $v_j$ are equal. Indeed, equality in the variance and Jensen inequalities forces constant $q_{\ell}$; $A_i\chi=1$ then forces that common uncertainty to equal $v_i$, and $y>0$ makes it also $v_j$. In the exceptional isotropic case,
\[
F(y)=\min\{\norm{b_A}^2+x+y,v_i\}-\min\{\norm{b_A}^2+y,v_i\}
\]
is nonnegative and nonincreasing directly. At a zero with an inactive background, the full root is positive, so $F'(y)<0$; the same argument holds from the inactive side of a threshold. Therefore starting at $F(y_0)\ge0$ and decreasing $y$ keeps $F$ nonnegative and weakly increases it. This proves the proposition.
\end{proof}

\subsection{Strategic instructions}\label{app:reports}

\paragraph{A lower bound.}
Partition the dimensions into nonempty sets $C,U$. Order coordinates as $(C,U)$ and write any residual as $d=(x,y)$, where $x\in\R^C$ and $y\in\R^U$. Put $R_U=R(y,V_U)$ and $m_C=\min_{i\in C}v_i$. Then
\begin{equation}\label{eq:reportbound}
 R((x,y),V)\ge\min\{R_U,m_C\}.
\end{equation}
If $R_U>m_C$, the inequality is strict at every finite $x$.

To prove the bound, write the objective in~\eqref{eq:R} as $Q(x,u)$. Its minimum over the unit ball occurs at $u=0$ or a unit vector, because it is affine in the squared length of $u$ along each ray. At $u=0$, $Q(x,u)\ge\norm y^2\ge R_U$. For a unit vector $u=(s,tq)$ with $t>0$, $\norm q=1$, and $\norm s^2+t^2=1$, put $z=q^{\top}y$. Minimizing the quadratic in $x$ gives $x=zs/t$ and
\begin{align*}
 Q(x,u)
 &\ge\norm y^2-z^2+s^{\top}V_Cs+t^2q^{\top}V_Uq\\
 &\ge t^2\bigl[\norm y^2-z^2+q^{\top}V_Uq\bigr]
 +(1-t^2)\bigl[\norm y^2-z^2+m_C\bigr]\\
 &\ge t^2R_U+(1-t^2)m_C.
\end{align*}
For a unit vector with $u_U=0$, $Q(x,u)\ge\norm y^2+m_C$. These bounds prove~\eqref{eq:reportbound}. If $R_U>m_C$, they are strict for every candidate $u$; continuity and compactness give strictness of the minimum for each finite $x$.

\begin{proof}[Proof of~Proposition~\ref{prop:truthsafe}]
We first prove part~(ii). The lower bound $R((d_C,b_U),V)\ge\min\{R_U,m_C\}$ is~\eqref{eq:reportbound}. Truthful instructions attain $R_U$, so they are optimal if $R_U\le m_C$. For $i^*\in\arg\min_{i\in C}v_i$, choose $d_C\in\R^C$ with $d_{i^*}=M$ and $d_i=0$ for $i\in C\setminus\{i^*\}$, and let $d_M=(d_C,b_U)$. The direction parallel to $d_M$ gives
\[
 R(d_M,V)\le
 \frac{M^2m_C+\sum_{j\in U}v_jb_j^2}{M^2+\norm{b_U}^2}
 \longrightarrow m_C.
\]
Thus the infimum is $\min\{R_U,m_C\}$. If $R_U>m_C$, the loss $R(d_M,V)$ is below $R_U$ for every sufficiently large $M$ and converges to $m_C$, while the strict part of~\eqref{eq:reportbound} rules out a finite optimum. Either sign of $M$ gives the same loss because diagonal covariance makes~\eqref{eq:R} invariant to coordinate sign changes.

For part~(i), part~(ii) shows that truthful instructions are optimal for every $b_U$ if and only if $R_U\le m_C$ for every $b_U$. By Lemma~\ref{cor:ball}, $R_U$ is at most the largest uncertainty on $U$, and $R_U=v_j$ when $b_U=se_j$ with $s^2\ge v_j$. The condition is therefore $\max_{j\in U}v_j\le m_C$, which is uniform safety by Theorem~\ref{thm:safe}(i).
\end{proof}

\section{Extensions: proofs}\label{app:extensions}

\subsection{Correlated information}\label{app:correlation}

Proposition~\ref{prop:robustgeneral} is proved in Appendix~\ref{app:robust}, together with Theorem~\ref{thm:robust}. For $V\succ0$, an active optimal direction satisfies $(V+\lambda I)u^*=(u^{*\top}d)d$. If $d_C=0$, its communicated block therefore obeys
\[
 u_C^*=-(V_C+\lambda I)^{-1}V_{CU}u_U^*.
\]
This gives the two-dimensional guardrail discussed in Subsection~\ref{sec:correlation}. Restricting the variational choice in~\eqref{eq:generalvalue} to $u_C=0$ also gives $R((0,b_U),V)\le R(b_U,V_U)$.

\subsubsection{Uniform safety}

\begin{proof}[Proof of Proposition~\ref{prop:safegeneral}]
If $V_{CU}=0$, rotate separately within $C$ and $U$ to diagonalize the two covariance blocks. This preserves losses and maps communication of $C$ to correction of all coordinates in its rotated block. Theorem~\ref{thm:safe}(i) then gives uniform safety exactly when $\lambda_{\min}(V_C)\ge\lambda_{\max}(V_U)$.

It remains to rule out uniform safety when $V_{CU}\ne0$. Choose $z$ with $V_{CU}z\ne0$ and $\ell>0$, and normalize
\[
 u\propto
 \begin{pmatrix}-(V_C+\ell I)^{-1}V_{CU}z\\z\end{pmatrix},
 \qquad\norm u=1.
\]
Set $\beta=\sqrt{u^{\top}Vu+\ell}$ and $d=(V+\ell I)u/\beta$. Then $d_C=0$, $u_C\ne0$, and $u^{\top}d=\beta$, so
\[
 (dd^{\top}-V)u=\ell u.
\]
Because $dd^{\top}-V$ is strictly negative on the space orthogonal to $d$, it has at most one positive eigenvalue. Thus $\ell$ is its largest eigenvalue and $u$ is an optimal direction at residual $d$.

Let $x$ equal $u_C$ on $C$ and zero elsewhere, and set $b=d+\varepsilon x$. Communicating $C$ leaves $d$. With $\sigma=\norm{u_C}^2\in(0,1)$, the same candidate direction $u$ gives
\[
 R(b,V)\le R(d,V)-2\varepsilon\beta \sigma
                  +\varepsilon^2\sigma(1-\sigma)<R(d,V)
\]
for sufficiently small $\varepsilon>0$. Hence communicating $C$ is harmful at this misalignment vector.
\end{proof}

\subsubsection{When every individual instruction is harmful}\label{app:all-messages-harmful}

Take
\[
 b=\begin{pmatrix}1\\1\end{pmatrix},\qquad
 V=\begin{pmatrix}1&-2/3\\-2/3&1\end{pmatrix}.
\]
The covariance eigenvalues are $1/3$ and $5/3$. Under silence, $bb^{\top}-V$ has largest eigenvalue $5/3$, so $L(\varnothing)=2-5/3=1/3$. Correcting dimension~1 leaves $d=(0,1)^{\top}$ and
\[
 dd^{\top}-V=\begin{pmatrix}-1&2/3\\2/3&0\end{pmatrix},
 \qquad \lambda(d,V)=\frac13.
\]
By symmetry,
\[
 L(\varnothing)=\frac13<\frac23=L(\{1\})=L(\{2\}).
\]
Thus silence uniquely minimizes loss with at most one truthful instruction, even after the guardrail is reoptimized. Communicating both dimensions gives zero loss but requires two instructions.

\subsection{Known distributions}\label{app:severe}

\subsubsection{The large-misalignment limit}

Fix $V\succ0$ and a single distribution $F\in\cP(V)$. As in Subsection~\ref{sec:bayesian}, $R_F(d)$ is the infimum expected loss over closed delegation sets. For each instruction set $C$ with truthful instructions, define $\ell(C)=0$ if $d^C=0$ and otherwise
\[
 \ell(C)=\frac{(d^C)^{\top}Vd^C}{\norm{d^C}^2}.
\]

\begin{lemma}[The large-misalignment limit]\label{lem:largebiaslimit}
For every instruction set~$C$ with truthful instructions,
\begin{equation}\label{eq:agendaasymptotic}
 \lim_{\alpha\to\infty}R(\alpha d^C,V)
 =\lim_{\alpha\to\infty}R_F(\alpha d^C)
 =\ell(C).
\end{equation}
\end{lemma}

\begin{proof}
Fix a nonzero residual $d$ and put $e=d/\norm d$. In~\eqref{eq:generalvalue}, choosing $u=e$ gives $R(\alpha d,V)\le e^{\top}Ve$. At an optimizing direction $u_\alpha^*$, oriented so that $u_\alpha^{*\top}d\ge0$, nonnegativity and boundedness of
\[
 \alpha^2\bigl[\norm d^2-(u_\alpha^{*\top}d)^2\bigr]
\]
imply $u_\alpha^*\to e$. Therefore
\[
 e^{\top}Ve\ge R(\alpha d,V)\ge u_\alpha^{*\top}Vu_\alpha^*
 \longrightarrow e^{\top}Ve.
\]

For the known distribution, let $X=e^{\top}\theta$ and $\beta=\alpha\norm d$. The halfspace $\{a:e^{\top}a\le0\}$ incurs loss $X^2$ when $X> -\beta$ and $\beta^2$ otherwise. This loss is bounded by $X^2$ and converges pointwise to it, so its expectation converges to $e^{\top}Ve$. By \citet[Proposition~8]{frankel2016}, this halfspace is asymptotically optimal over closed delegation sets for the fixed law $F$, which has finite second moments. Thus $R_F(\alpha d)\to e^{\top}Ve$ as well. If $d=0$, both losses are zero under full discretion.

These limits apply at every instruction set, proving~\eqref{eq:agendaasymptotic}.
\end{proof}

\subsubsection{Harmful communication with a known distribution}

\begin{proof}[Proof of Proposition~\ref{prop:largebias}]
Let $C$ fail uniform safety and write $U=\cN\setminus C$. We construct $b$ such that $\ell(C)>\ell(\varnothing)$.

If $V_{CU}\ne0$, choose $y$ with $z=V_{CU}y\ne0$ and set $b=(-\varepsilon z,y)$. Then $\ell(C)=y^{\top}V_Uy/\norm y^2$ and
\[
 b^{\top}Vb-\ell(C)\norm b^2
 =\varepsilon^2\bigl[z^{\top}V_Cz-\ell(C)\norm z^2\bigr]
   -2\varepsilon\norm z^2<0
\]
for sufficiently small $\varepsilon>0$. Thus $\ell(\varnothing)<\ell(C)$.

If $V_{CU}=0$, Proposition~\ref{prop:safegeneral} gives $\lambda_{\min}(V_C)<\lambda_{\max}(V_U)$. Let $p,q$ be unit eigenvectors for these two eigenvalues and choose $b=(p,q)$. Then
\[
 \ell(\varnothing)
 =\frac{\lambda_{\min}(V_C)+\lambda_{\max}(V_U)}2
 <\lambda_{\max}(V_U)=\ell(C).
\]
In either case, the limits for fixed instruction sets proved above give
\[
 R_F(\alpha d^C)-R_F(\alpha b)
 \longrightarrow\ell(C)-\ell(\varnothing)>0.
\]
Any sufficiently large $\alpha$ therefore yields the claimed harmful communication under the same known law $F$.
\end{proof}

\bibliographystyle{plainnat}
\bibliography{refs}

@misc{gaowolitzky2026,
  author = {Gao, Eric and Wolitzky, Alexander},
  title  = {Training for Alignment},
  year   = {2026},
  note   = {Working paper, arXiv:2610.40684}
}

@misc{he2026priors,
  author = {He, Wei and Li, Fei and Li, Jiangtao and McGovern, Terrence and Napp, Jan Benedikt and Ye, Hanqing and Zheng, Wenjun},
  title  = {Delegation without Priors},
  year   = {2026},
  note   = {Working paper, arXiv:2609.35156}
}

@article{crawford1982,
  author  = {Crawford, Vincent P. and Sobel, Joel},
  title   = {Strategic Information Transmission},
  journal = {{Econometrica}},
  year    = {1982},
  volume  = {50},
  number  = {6},
  pages   = {1431--1451}
}

@article{dessein2002,
  author  = {Dessein, Wouter},
  title   = {Authority and Communication in Organizations},
  journal = {{Review of Economic Studies}},
  year    = {2002},
  volume  = {69},
  number  = {4},
  pages   = {811--838}
}

@article{frankel2014,
  author  = {Frankel, Alexander},
  title   = {Aligned Delegation},
  journal = {{American Economic Review}},
  year    = {2014},
  volume  = {104},
  number  = {1},
  pages   = {66--83}
}

@article{frankel2016,
  author  = {Frankel, Alexander},
  title   = {Delegating Multiple Decisions},
  journal = {{American Economic Journal: Microeconomics}},
  year    = {2016},
  volume  = {8},
  number  = {4},
  pages   = {16--53}
}

@inproceedings{hadfieldmenell2019,
  author    = {Hadfield-Menell, Dylan and Hadfield, Gillian K.},
  title     = {Incomplete Contracting and {AI} Alignment},
  booktitle = {{Proceedings of the 2019 AAAI/ACM Conference on AI, Ethics, and Society (AIES '19)}},
  year      = {2019},
  pages     = {417--422},
  publisher = {{Association for Computing Machinery}},
  address   = {New York, NY, USA}
}

@inproceedings{cirl2016,
  author    = {Hadfield-Menell, Dylan and Dragan, Anca and Abbeel, Pieter and Russell, Stuart},
  title     = {Cooperative Inverse Reinforcement Learning},
  booktitle = {{Advances in Neural Information Processing Systems 29 (NIPS 2016)}},
  year      = {2016},
  pages     = {3909--3917},
  publisher = {{Curran Associates, Inc.}}
}

@phdthesis{holmstrom1977,
  author  = {Holmstr{\"o}m, Bengt},
  title   = {On Incentives and Control in Organizations},
  type    = {{PhD} dissertation},
  school  = {{Stanford University}},
  address = {Stanford, CA},
  year    = {1977}
}

@incollection{holmstrom1984,
  author    = {Holmstr{\"o}m, Bengt},
  title     = {On the Theory of Delegation},
  booktitle = {{B}ayesian Models in Economic Theory},
  editor    = {Boyer, Marcel and Kihlstrom, Richard},
  year      = {1984},
  pages     = {115--141},
  publisher = {{North-Holland}},
  address   = {Amsterdam}
}

@unpublished{kleiner2025,
  author = {Kleiner, Andreas},
  title  = {Optimal Delegation in a Multidimensional World},
  note   = {Working paper, CRC TR 224 Discussion Paper No. 784},
  year   = {2026},
  month  = sep,
}

@article{alonso2026,
  title={Robust delegation},
  author={Alonso, Ricardo and Gan, Tan and Hu, Ju},
  journal={arXiv preprint arXiv:2612.19784},
  year={2026}
}

@article{gilboa1989,
  author  = {Gilboa, Itzhak and Schmeidler, David},
  title   = {Maxmin Expected Utility with Non-Unique Prior},
  journal = {Journal of Mathematical Economics},
  volume  = {18},
  number  = {2},
  pages   = {141--153},
  year    = {1989}
}

@unpublished{jia2026,
  author = {Jia, Zhiyuan},
  title  = {Random Cap: Optimal Informationally Robust Delegation},
  note   = {Working paper, arXiv:2608.19846},
  year   = {2026},
}

@article{alonso2026advice,
  title={Robust Advice from Artificial Intelligence},
  author={Alonso, Ricardo and Gan, Tan and Hu, Ju},
  journal={arXiv preprint arXiv:2612.19770},
  year={2026}
}

@unpublished{fudenbergliang2026,
  author = {Fudenberg, Drew and Liang, Annie},
  title  = {Friend or Foe: Delegating to an {AI} Whose Alignment Is Unknown},
  note   = {Working paper, June 22, 2026 version},
  year   = {2026},
}

@techreport{dworczaksmolin2026,
  author      = {Dworczak, Piotr and Smolin, Alex},
  title       = {Robust Trust},
  institution = {Toulouse School of Economics},
  type        = {TSE Working Paper},
  number      = {1709},
  year        = {2026},
  month       = feb,
}

@techreport{bergemann2026,
  author      = {Bergemann, Dirk and Koh, Andrew and Morris, Stephen},
  title       = {Mechanism Design for Alignment and Control},
  institution = {Cowles Foundation, Yale University},
  type        = {Cowles Foundation Discussion Paper},
  number      = {2557},
  year        = {2026},
  month       = sep,
}

@inproceedings{greenblatt2024,
  author    = {Greenblatt, Ryan and Shlegeris, Buck and Sachan, Kshitij and Roger, Fabien},
  title     = {{AI} Control: Improving Safety Despite Intentional Subversion},
  booktitle = {Proceedings of the 41st International Conference on Machine Learning},
  series    = {Proceedings of Machine Learning Research},
  volume    = {235},
  pages     = {16295--16336},
  publisher = {PMLR},
  year      = {2024},
}

@inproceedings{park2026,
  author    = {Park, Charlotte and Donahue, Kate and Raghavan, Manish},
  title     = {When to Ask a Question: Understanding Communication Strategies in Generative {AI} Tools},
  booktitle = {7th Symposium on Foundations of Responsible Computing (FORC 2026)},
  series    = {Leibniz International Proceedings in Informatics},
  volume    = {368},
  pages     = {7:1--7:25},
  publisher = {Schloss Dagstuhl -- Leibniz-Zentrum f{\"u}r Informatik},
  year      = {2026},
}

@techreport{kimbrough2026,
  author      = {Kimbrough, Erik O. and McDavid, Brennan and Vazirian, Diba},
  title       = {Trust, Delegation, and Alignment in Human--{AI} Decision Making},
  institution = {Economic Science Institute, Chapman University},
  type        = {ESI Working Paper},
  number      = {26-11},
  year        = {2026},
  month       = aug,
}

@inproceedings{milli2017,
  author    = {Milli, Smitha and Hadfield-Menell, Dylan and Dragan, Anca and Russell, Stuart},
  title     = {Should Robots Be Obedient?},
  booktitle = {Proceedings of the Twenty-Sixth International Joint Conference on Artificial Intelligence},
  pages     = {4754--4760},
  publisher = {IJCAI},
  year      = {2017},
}

\newpage
\section*{Online Appendix}
\setcounter{section}{0}
\renewcommand{\thesection}{OA.\arabic{section}}
\renewcommand{\theHsection}{OA.\arabic{section}}
\newcommand{\oanumbering}[1]{\counterwithout{#1}{section}\setcounter{#1}{0}%
  \expandafter\def\csname the#1\endcsname{OA.\arabic{#1}}%
  \expandafter\def\csname theH#1\endcsname{OA.\arabic{#1}}}
\oanumbering{theorem}\oanumbering{proposition}\oanumbering{lemma}
\oanumbering{corollary}\oanumbering{example}\oanumbering{remark}

\section{Additional results}\label{app:additional}

\subsection{Independent information and linear guardrails}\label{app:independence}

In the main model, the user knows that the components of the state are uncorrelated. Suppose she also knows that they are independent, so that the ambiguity set shrinks to
\[
\cP_{\mathrm{ind}}(V):=\bigl\{F\in\cP(V):\ \theta_1,\ldots,\theta_n\text{ are independent under }F\bigr\}.
\]
A smaller ambiguity set cannot raise the worst-case loss of any guardrail. The next result shows that it does not lower the loss of the best linear guardrail. As in the appendices, we work in coordinates in which the user's ideal action is $\theta$ and the AI's is $\theta+d$. Write a linear guardrail as $D(u,c)=\{a:u^{\top}a\le c\}$, with $\norm{u}=1$ and $c\in\R$; the guardrail $D^*$ in Theorem~\ref{thm:robust} has $c=0$.

\begin{proposition}[Linear guardrails with independent information]\label{prop:independent}
Let $V=\operatorname{diag}(v_1,\ldots,v_n)\succ0$ and $d\in\R^n$. For every linear guardrail $D(u,c)$,
\[
\sup_{F\in\cP_{\mathrm{ind}}(V)}\E_F\norm{a_{D(u,c)}(\theta;d)-\theta}^2\ \ge\ R(d,V).
\]
Full discretion attains $R(d,V)$ if $h(d)\le1$, and the halfspace $D^*$ of Theorem~\ref{thm:robust} attains it if $h(d)>1$. Hence, among linear guardrails and full discretion, the optimal guardrail and the user's robust loss are the same under $\cP_{\mathrm{ind}}(V)$ as under $\cP(V)$.
\end{proposition}

Independence does not help because a linear guardrail responds to the state only through the weighted sum $u^{\top}\theta$. With independent components, this sum can still have variance $u^{\top}Vu$ while the guardrail binds in every state, the case in which the loss bound in Section~\ref{sec:wall} holds with equality. The communication results in Sections~\ref{sec:name} and~\ref{sec:harm} use the delegation problem only through the loss $R(\cdot,V)$. They therefore hold without change when the user knows that information is independent and chooses among linear guardrails.

The proposition is silent on guardrails that are not linear. When more than one dimension is misaligned, the distributions that attain the bound in the proof of Theorem~\ref{thm:robust} have dependent components, so that proof does not show that a linear guardrail remains optimal among all guardrails once information is known to be independent.

\begin{proof}[Proof of Proposition~\ref{prop:independent}]
Since $\cP_{\mathrm{ind}}(V)\subseteq\cP(V)$, the guardrail that is optimal in Theorem~\ref{thm:robust} has worst-case loss at most $R(d,V)$ over $\cP_{\mathrm{ind}}(V)$. It remains to prove the displayed inequality.

Fix $D(u,c)$ and write $X=u^{\top}\theta$, $\beta=u^{\top}d$, and $\nu=u^{\top}Vu$. The AI chooses $\theta+d$ if $X+\beta\le c$ and $\theta+d-(X+\beta-c)u$ otherwise. The user's loss is therefore $\norm{d}^2$ when the guardrail does not bind and $\norm{d}^2-\beta^2+(X-c)^2$ when it binds.

For $\varepsilon>0$, let $W_1,\ldots,W_n$ be independent, with
\[
W_i=-\varepsilon\ \text{ with probability }\frac{v_i}{v_i+\varepsilon^2},\qquad
W_i=\frac{v_i}{\varepsilon}\ \text{ with probability }\frac{\varepsilon^2}{v_i+\varepsilon^2},
\]
and set $\theta_i=W_i$ if $u_i\ge0$ and $\theta_i=-W_i$ otherwise. Each $\theta_i$ has mean zero and variance $v_i$, so the law $F_\varepsilon$ of $\theta$ lies in $\cP_{\mathrm{ind}}(V)$. Moreover, $\E X=0$, $\E X^2=\nu$, and
\[
X=\sum_i|u_i|W_i\ \ge\ -\varepsilon\norm{u}_1,\qquad\text{where }\norm{u}_1=\sum_i|u_i|.
\]

Suppose first that $c<\beta$. For $\varepsilon<(\beta-c)/\norm{u}_1$, the guardrail binds in every state, and the user's expected loss under $F_\varepsilon$ is
\[
\norm{d}^2-\beta^2+\E(X-c)^2=\norm{d}^2-\beta^2+\nu+c^2\ \ge\ \norm{d}^2-(u^{\top}d)^2+u^{\top}Vu.
\]

Suppose instead that $c\ge\beta$, and let $B=\{X+\beta>c\}$ be the event that the guardrail binds. As $\varepsilon\to0$, the probability that $W_i=-\varepsilon$ for every $i$ converges to one, and on that event $X=-\varepsilon\norm{u}_1<0\le c-\beta$. Hence $\Pr(B)\to0$ and $X\to0$ in probability. Outside $B$, $X$ lies between $-\varepsilon\norm{u}_1$ and $c-\beta$, so $X^2\mathbf 1_{B^c}$ is bounded and $\E[X^2\mathbf 1_{B^c}]\to0$; consequently $\E[X^2\mathbf 1_B]\to\nu$. By the Cauchy--Schwarz inequality, $|\E[X\mathbf 1_B]|\le\sqrt{\nu\Pr(B)}\to0$. The expected loss under $F_\varepsilon$ is
\begin{align*}
\norm{d}^2+\E\bigl[\bigl((X-c)^2-\beta^2\bigr)\mathbf 1_B\bigr]
&=\norm{d}^2+\E[X^2\mathbf 1_B]-2c\,\E[X\mathbf 1_B]+(c^2-\beta^2)\Pr(B)\\
&\longrightarrow\ \norm{d}^2+\nu.
\end{align*}

In both cases, the worst-case loss of $D(u,c)$ over $\cP_{\mathrm{ind}}(V)$ is at least
\[
\min_{\norm{w}\le1}\bigl[\norm{d}^2-(w^{\top}d)^2+w^{\top}Vw\bigr]:
\]
the first bound is the bracketed term at $w=u$, and the second exceeds the term at $w=0$. By~\eqref{eq:R}, this minimum equals $R(d,V)$.
\end{proof}

\subsection{Further interaction results}\label{app:interaction-details}

Proposition~\ref{prop:helpful} shows that two instructions are weak complements when the instruction on the less uncertain dimension is weakly beneficial. This subsection describes how two instructions interact when that condition may fail. Proposition~\ref{prop:interactions} gives the sign of the interaction for any pair of instructions. Corollary~\ref{cor:interactionrank} then gives conditions based only on relative uncertainty: the instructions are weak complements if both dimensions are at least as uncertain as every misaligned dimension left uncommunicated, and weak substitutes if both are no more uncertain than any of those dimensions and the ratio of misalignment to uncertainty on those dimensions is at least one. Table~\ref{tab:interaction-signs} gives an example of each sign.

Throughout this subsection, $V$ is diagonal, and $R_U$, $g_U$, and $\lambda_U$ use the residual-set notation of Appendix~\ref{app:calculus}.

Fix an instruction set $C$ and distinct $i,j\notin C$, and put $A=\cN\setminus(C\cup\{i,j\})$. The interaction defined in Subsection~\ref{sec:interactions} is
\begin{align}\label{eq:interaction-residual}
\Gamma_{ij}(C)
&=R_{A\cup\{i\}}+R_{A\cup\{j\}}-R_A-R_{A\cup\{i,j\}}\notag\\
&=\lambda_{A\cup\{i,j\}}+\lambda_A
-\lambda_{A\cup\{i\}}-\lambda_{A\cup\{j\}}.
\end{align}
Here $A$ contains the dimensions left uncommunicated after both instructions.

\begin{proposition}[Exact interactions among instructions]\label{prop:interactions}
\leavevmode
\begin{enumerate}
\item[(i)] Under imposed full discretion, $\Gamma_{ij}(C)=0$. The same holds under optimal delegation if all four residual problems in \eqref{eq:interaction-residual} use full discretion. If $V=vI$ for some $v>0$, then $\Gamma_{ij}(C)\ge0$.
\item[(ii)] Suppose $V$ is diagonal. Set $U=\cN\setminus C=A\cup\{i,j\}$ and
\begin{equation*}
t=\lambda_A,\qquad
\alpha=\lambda_{A\cup\{i\}}-t,\qquad
\beta=\lambda_{A\cup\{j\}}-t,\qquad z=t+\alpha+\beta.
\end{equation*}
Then $\alpha,\beta\ge0$ and $\Gamma_{ij}(C)=\lambda_U-z$. If $\alpha\beta=0$, the instructions are weak complements. If $\alpha\beta>0$, then
\begin{equation*}
\operatorname{sgn}\Gamma_{ij}(C)
=\operatorname{sgn}\left[\sum_{\ell\in U}\frac{b_{\ell}^2}{v_{\ell}+z}-1\right].
\end{equation*}
\end{enumerate}
\end{proposition}

\begin{corollary}[High- and low-uncertainty pairs]\label{cor:interactionrank}
Suppose $V$ is diagonal and $b_i^2,b_j^2>0$. Let $A^+=\{\ell\in A:b_{\ell}^2>0\}$.
\begin{enumerate}
\item[(i)] If $A^+=\varnothing$, or if $v_i,v_j\ge\max_{\ell\in A^+}v_{\ell}$, then $\Gamma_{ij}(C)\ge0$ at every level of misalignment.
\item[(ii)] If $A^+\neq\varnothing$, $v_i,v_j\le\min_{\ell\in A^+}v_{\ell}$, and $g_A(0)\ge1$, then $\Gamma_{ij}(C)\le0$.
\end{enumerate}
In either case the sign is strict if $\alpha\beta>0$ and at least one dimension in $A^+$ has a strict uncertainty inequality with at least one member of the pair. In part~(ii), $\alpha\beta>0$ is automatic.
\end{corollary}

\begin{proof}[Proof of Proposition~\ref{prop:interactions} and Corollary~\ref{cor:interactionrank}]

For part~(i), consider any residual set $B$. Full discretion gives the additive loss $\norm{b_B}^2$, so the interaction is zero. If $V=vI$, Theorem~\ref{thm:robust} gives $R_B=\min\{\norm{b_B}^2,v\}$, a concave function of $\norm{b_B}^2$. The totals $\norm{b_A}^2+b_i^2$ and $\norm{b_A}^2+b_j^2$ are less spread than $\norm{b_A}^2$ and $\norm{b_A}^2+b_i^2+b_j^2$ and have the same sum, so concavity gives $\Gamma_{ij}(C)\ge0$.

For part~(ii), cancellation of squared misalignment in \eqref{eq:interaction-residual} gives
\[
\Gamma_{ij}(C)=\lambda_U+\lambda_A-\lambda_{A\cup\{i\}}-\lambda_{A\cup\{j\}}=\lambda_U-z.
\]
Adding a nonnegative term to $g_B$ cannot decrease its truncated root. Hence $\alpha,\beta\ge0$, and if $\alpha=0$, then $\Gamma_{ij}(C)=\lambda_U-\lambda_{A\cup\{j\}}\ge0$, with the analogous conclusion if $\beta=0$. If $\alpha\beta>0$, the two single-addition roots and $z$ are positive. Since $g_U$ is strictly decreasing and $g_U(\lambda_U)=1$, the difference $\lambda_U-z$ has the sign of $g_U(z)-1$.

For the corollary, put $\omega=1-g_A(t)\ge0$. When $\alpha\beta>0$, the single-addition root equations imply
\begin{align*}
b_i^2&=(v_i+t+\alpha)\left[\omega+\alpha\sum_{\ell\in A}\frac{b_{\ell}^2}{(v_{\ell}+t)(v_{\ell}+t+\alpha)}\right],\\
b_j^2&=(v_j+t+\beta)\left[\omega+\beta\sum_{\ell\in A}\frac{b_{\ell}^2}{(v_{\ell}+t)(v_{\ell}+t+\beta)}\right].
\end{align*}
Substitution into $g_U(z)-1$ gives the decomposition
\begin{align}\label{eq:interactiondecomposition}
g_U(z)-1
={}&\omega\left(1-\frac{\beta}{v_i+z}-\frac{\alpha}{v_j+z}\right)\notag\\
&+\alpha\beta\!\sum_{\ell\in A}\frac{b_{\ell}^2}{(v_{\ell}+t)(v_{\ell}+z)}
\!\left\{\frac{v_i-v_{\ell}}{(v_i+z)(v_{\ell}+t+\alpha)}
+\frac{v_j-v_{\ell}}{(v_j+z)(v_{\ell}+t+\beta)}\right\}.
\end{align}
For example, each summand follows from the identity
\[
\frac{\alpha(v_i+t+\alpha)}{(v_i+z)(v_{\ell}+t+\alpha)}
-\frac{\alpha}{v_{\ell}+z}
=\frac{\alpha\beta(v_i-v_{\ell})}{(v_i+z)(v_{\ell}+t+\alpha)(v_{\ell}+z)}
\]
and its counterpart exchanging $i,\alpha$ and $j,\beta$.

The decomposition determines the sign of the interaction. The coefficient of $\omega$ is strictly positive, because
\[
\frac{\beta}{v_i+z}+\frac{\alpha}{v_j+z}
<\frac{\alpha+\beta}{z}\le1.
\]
If the uncertainty on both dimensions of the pair is at least that on every positive-weight background dimension, every term in \eqref{eq:interactiondecomposition} is nonnegative. If both are below the background and $g_A(0)\ge1$, then $g_A(t)=1$, so $\omega=0$ and all terms are nonpositive. Positive misalignment on the pair implies $\alpha,\beta>0$ in this latter case, including at $g_A(0)=1$. A strict uncertainty inequality with a positive-weight background coordinate gives a strictly signed summand. If the background has no misalignment, the sum vanishes and $\omega=1$, giving complementarity also in that case.
\end{proof}

\paragraph{Examples with both interaction signs.}
The following diagonal examples, reported in Table~\ref{tab:interaction-signs}, have active constraints in all four residual problems. The first pair is beneficial and complementary; the second pair backfires and is substitutable. The roots $(\lambda_{\{3\}},\lambda_{\{1,3\}},\lambda_{\{2,3\}},\lambda_{\{1,2,3\}})$ are $(1,7,7,16)$ in the first row and $(3,15,15,24)$ in the second. Subtracting them from the totals of squared misalignment gives the displayed losses.

\begin{table}[htbp]
\centering
\caption{Losses and interactions in two examples with uncorrelated information. The vector $b^2=(b_1^2,b_2^2,b_3^2)$ lists the squared misalignment. The $R_U$ columns index dimensions left uncommunicated, rather than instructions given.}
\label{tab:interaction-signs}
\begin{tabular}{lrrrrr}
\toprule
Primitives & $R_{\{1,2,3\}}$ & $R_{\{2,3\}}$ & $R_{\{1,3\}}$ & $R_{\{3\}}$ & $\Gamma_{12}(\varnothing)$\\
\midrule
$v=(8,8,2),\ b^2=(10,10,3)$ & 7 & 6 & 6 & 2 & 3\\
$v=(6,6,21),\ b^2=(7,7,24)$ & 14 & 16 & 16 & 21 & $-3$\\
\bottomrule
\end{tabular}
\end{table}

\subsection{Bounded strategic instructions}\label{app:bounded-reports}

The following result extends Proposition~\ref{prop:truthsafe}(ii) to induced misalignment of bounded norm.

\begin{proposition}[Bounded strategic instructions]\label{prop:bounded-reports}
Suppose $V=\operatorname{diag}(v_1,\ldots,v_n)\succ0$, the communicated and uncommunicated sets $C,U$ are nonempty, and the induced misalignment $d_C\in\R^C$ must satisfy $\norm{d_C}\le M$ for some $M\ge0$. Choose $i^*\in\arg\min_{i\in C}v_i$ and put $R_U=R(b_U,V_U)$. Let $e_{i^*}^C\in\R^C$ be the unit vector on dimension $i^*$. Then
\[
 \min_{\norm{d_C}\le M}R((d_C,b_U),V)
 =\min\{R_U,R((M e_{i^*}^C,b_U),V)\}.
\]
\end{proposition}

Thus an optimal instruction either corrects all communicated misalignment or uses the full allowed magnitude on a least uncertain communicated dimension.

\begin{proof}
At a fixed norm $\norm{d_C}=r$, concentrating $d_C$ on $i^*$ maximizes
\[
 \sum_{i\in C}\frac{d_i^2}{v_i+\lambda}
 \le\frac{r^2}{v_{i^*}+\lambda}
 \qquad(\lambda\ge0).
\]
It therefore weakly increases the value of guardrail design determined by the secular equation, without changing squared residual misalignment, and weakly lowers loss. The argument for fixed instruction sets in the proof of Proposition~\ref{prop:selection}(ii) shows that $R((\sqrt z e_{i^*}^C,b_U),V)$ is weakly single-peaked in $z\ge0$, including when $b_U=0$. Its minimum on $[0,M^2]$ is consequently at an endpoint. These endpoints give the displayed formula.
\end{proof}

\section{Calculations for the examples}\label{app:examples}

\subsection{Misalignment and uncertainty}\label{app:thresholds}

For Example~\ref{ex:interval}, let $L_0(x,t)$ be the loss under silence and $L_i(x,t)$ the loss after communicating dimension~$i$. Each loss includes optimal delegation. For two residual dimensions with squared misalignment $x,y\ge0$ and uncertainty levels $p,q>0$, Theorem~\ref{thm:robust} gives
\[
\Psi(x,y;p,q)
=x+y-\left[\frac{x+y-p-q+\sqrt{(x-y-p+q)^2+4xy}}2\right]_+.
\]
This follows by solving $x/(p+\lambda)+y/(q+\lambda)=1$ when $x/p+y/q>1$; otherwise the loss is $x+y$. Hence
\[
L_1(x,t)=\Psi(1,1;4,t),\qquad
L_2(x,t)=\Psi(x,1;3/2,t),\qquad
L_3(x,t)=\Psi(x,1;3/2,4).
\]
Under silence, $L_0=x+2-\lambda_0$, where $\lambda_0$ is the nonnegative truncated root of
\[
\frac{x}{3/2+\lambda_0}+\frac1{4+\lambda_0}+\frac1{t+\lambda_0}=1.
\]

Silence is never optimal in this family. Choose a dimension with maximal uncertainty among those with nonzero misalignment. If the other misaligned dimensions are not all at that uncertainty level, their optimized loss is strictly below it, by the weighted-average formula and the full-discretion condition in Lemma~\ref{cor:ball}. Lemma~\ref{lem:criterion} then makes the correction strictly beneficial. The only remaining profile is $x=0,t=4$; correcting dimension~2 leaves loss $1<4$, so the same criterion applies.

\paragraph{Varying the uncertainty on dimension~3.}
Set $x=3$ and write
\[
L_1(t)=\min\left\{2,\frac{t+6-\sqrt{(t-4)^2+4}}2\right\},\qquad
L_2(t)=\frac{t+11/2-\sqrt{(t+1/2)^2+12}}2,
\]
while $L_3(t)=c:=(19-\sqrt{129})/4<2$. The function $L_2$ is strictly increasing and satisfies $L_2(4)=c$. For $t\ge4$, $L_1=2>c$, so the instruction on dimension~3 is uniquely optimal for $t>4$ and ties only with the instruction on dimension~2 at $t=4$.

For $0<t<4/3$, put $\lambda_1=2-L_1(t)>0$. The secular equation yields
\[
t=\frac{4+\lambda_1}{3+\lambda_1}-\lambda_1,\qquad
\operatorname{sgn}(L_2-L_1)
=\operatorname{sgn}\left(\lambda_1^2+\frac52\lambda_1-\frac{11}4\right).
\]
The first expression strictly decreases in $\lambda_1$. The polynomial's positive root is $(\sqrt{69}-5)/4$, corresponding to $t_0=(17-\sqrt{69})/20$. Hence the instruction on dimension~1 is uniquely optimal below $t_0$ and the instruction on dimension~2 between $t_0$ and $4$, with only these two tied at $t_0$. For $4/3\le t<4$, this follows from $L_2(t)<c<2=L_1(t)$.

The pairwise comparison continues beyond the optimum's switch to dimension~3. For $t\ge4/3$, $L_1=2$, and $L_2\le2$ exactly when
\[
\frac3{3/2+2}+\frac1{t+2}\ge1,
\]
that is, when $t\le5$. Thus $L_2\le L_1$ precisely on $[t_0,5]$, verifying the comparison following Proposition~\ref{prop:otherdim}.

\paragraph{Varying the misalignment on dimension~1.}
When $t=4$, dimensions~2 and~3 have the same uncertainty, so their squared misalignment can be combined in the secular equation. Thus
\[
L_0(x,4)=\Psi(x,2;3/2,4),\qquad
L_1(x,4)=2,\qquad
L_2(x,4)=L_3(x,4)=\Psi(x,1;3/2,4).
\]
Full discretion is optimal under silence for $x\le3/4$ and after an instruction on dimension~2 or~3 for $x\le9/8$. Above these cutoffs, the guardrail coefficients are those in Theorem~\ref{thm:robust}; under silence they are proportional to
\[
\left(\frac{\sqrt x}{3/2+\lambda_0},\frac1{4+\lambda_0},\frac1{4+\lambda_0}\right).
\]
For $x\le9/8$, $L_2=x+1$. On its active branch,
\[
L_2\ge2
\quad\Longleftrightarrow\quad
x+5/2\ge\sqrt{x^2+7x+9/4}
\quad\Longleftrightarrow\quad x\le2.
\]
Consequently the instruction on dimension~1 is uniquely optimal for $1<x<2$, all three instructions tie at $x=1,2$, and the instructions on dimensions~2 and~3 are optimal outside $[1,2]$, as in Figure~\ref{fig:interval}(b).

For the benefit of the instruction on dimension~1, the residual after it has $\lambda_U=0$ and $g_U(s)=2/(4+s)$. Therefore
\[
K_U(x)=\frac{x}{1-2/(4+x)}-x=\frac{2x}{x+2},\qquad x>0.
\]
By Lemma~\ref{lem:criterion}, this instruction is beneficial for $0<x<6$, neutral at $x=0,6$, and backfires for $x>6$. The same calculation verifies the strategic-instruction example in Subsection~\ref{sec:reports}: replacing $x$ by an induced squared misalignment $M^2>6$ lowers loss below the truthful loss $2$, and the loss approaches $3/2$.

\paragraph{The values at $x=3,t=4$.}
The preceding formulas give
\[
L_0=\frac{21-\sqrt{145}}4,\qquad
L_1=2,\qquad
L_2=L_3=\frac{19-\sqrt{129}}4.
\]
The corresponding values of guardrail design are $\lambda_0=(\sqrt{145}-1)/4$ and $\lambda_2=\lambda_3=(\sqrt{129}-3)/4$. These yield the benefits $L_0-L_1\approx0.24$ and $L_0-L_2\approx0.33$ in Subsection~\ref{sec:asym}. Two instructions leave only one misaligned dimension, so
\[
L(\{1,2\})=L(\{1,3\})=1,\qquad L(\{2,3\})=3/2.
\]
In particular, the benefit of the instruction on dimension~1 after the instruction on dimension~2 is $L_2-1=(15-\sqrt{129})/4\approx0.91$, as stated in Subsection~\ref{sec:interactions}.

\subsection{Optimal instruction sets need not be nested}\label{app:nonnest}

In Example~\ref{ex:nonnest}, Proposition~\ref{prop:exchange} rules out dimension~3 from an optimal instruction set of size at most two: each of dimensions~1 and~2 has strictly more misalignment and uncertainty, and at least one would have to be left uncommunicated. For one instruction, the remaining candidates are $\{1\}$, $\{2\}$, and $\{4\}$. Their losses satisfy
\[
L(\{4\})=\frac{41-\sqrt{849}}4<3<L(\{1\})=L(\{2\}).
\]
For the first equality, combine the equal-uncertainty residual dimensions~1 and~2 in the secular equation. For the strict lower bound on the other two losses, their residual squared misalignment sums to $12$, and their secular function at $9$ equals
\[
\frac6{4+9}+\frac4{1/2+9}+\frac2{10+9}=\frac{244}{247}<1.
\]
Their value of guardrail design is thus less than $9$ and their loss exceeds $3$. Silence is strictly worse than $\{4\}$ by Lemma~\ref{lem:criterion}, because the loss after the instruction on dimension~4 is below $v_4=10$. Thus $\{4\}$ is the unique optimum.

For two instructions, the candidates are $\{1,2\}$, $\{1,4\}$, and $\{2,4\}$. The two-dimensional formula gives
\[
L(\{1,2\})=\frac{33-\sqrt{657}}4<2
<\frac{29-\sqrt{393}}4=L(\{1,4\})=L(\{2,4\}).
\]
All instruction sets of size at most one cost at least $L(\{4\})>2$. These comparisons therefore establish the unique optimum with two instructions and the loss from requiring it to include dimension~4.

\end{document}